\documentclass[aps,prl,twocolumn,10pt,superscriptaddress,amsmath,amssymb,nofootinbib,floatfix]{revtex4-2}
\RequirePackage{silence}
\usepackage{graphicx}
\usepackage{booktabs}
\usepackage{xcolor}
\usepackage{microtype}
\definecolor{citec}{rgb}{0.00,0.50,0.25}
\definecolor{linkc}{rgb}{0.55,0.20,0.65}
\usepackage[colorlinks=true,citecolor=citec,linkcolor=linkc,urlcolor=linkc]{hyperref}
\let\bibl\l

\def\eg{{\it e.g.}}
\def\ie{{\it i.e.}}

\def\det{\operatorname{det}}%

\def\Tr{{\rm Tr}}

\newcommand{\be}{\begin{equation}}
\newcommand{\ee}{\end{equation}}
\newcommand{\best}{\begin{equation*}}
\newcommand{\eest}{\end{equation*}}
\newcommand{\bea}{\begin{eqnarray}}
\newcommand{\eea}{\end{eqnarray}}
\newcommand{\bear}{\begin{equation}\begin{aligned}}
\newcommand{\eear}{\end{aligned}\end{equation}}
\newcommand{\bes}{\begin{subequations}\begin{align}}
\newcommand{\ees}{\end{align}\end{subequations}}

\makeatletter
\newcommand{\polishl}{\csname\cf@encoding\string\l\endcsname}
\makeatother
\DeclareRobustCommand{\l}{\TextOrMath{\polishl}{\lambda}}

 \let\b=\beta \let\g=\gamma \let\d=\delta
     \let\l=\lambda
\let\m=\mu \let\n=\nu

\let\G=\Gamma \let\D=\Delta   
   
\let\om=\omega

\def\cA{{\cal A}}
\def\cB{{\cal B}}
\def\cC{{\cal C}}
\def\cD{{\cal D}}

\def\cK{{\cal K}}

\def\cN{{\cal N}}
\def\cO{{\cal O}}
\def\cP{{\cal P}}
\def\cQ{{\cal Q}}

\newcommand{\Mstar}{M_\star}

\newcommand{\Xm}{\varXi}%
\graphicspath{{figures/}}

\newcommand{\chk}{\check\phi}
\newcommand{\Pole}{\mathrm{div}\,}
\newcommand{\dg}{\mathrm{deg}}
\newcommand{\Ein}{\operatorname{Ein}}
\newcommand{\tb}{\bar\theta}
\newcommand{\Dc}{\Delta_\chi}
\newcommand{\sB}{\mathsf B}

\newcommand{\Gt}{G_\theta}
\newcommand{\dG}{\delta G}

\newcommand{\bMOM}{\beta_{\rm MOM}}

\newcommand{\ptitle}[1]{\paragraph*{\upshape\bfseries #1}}
\newcommand{\sh}{\mathsf h}
\newcommand{\expl}{\mathopen{\vcenter{\hbox{\scalebox{0.85}{$\Big\{$}}}}}
\newcommand{\expr}{\mathclose{\vcenter{\hbox{\scalebox{0.85}{$\Big\}$}}}}}

\begin{document}

\title{Ultraviolet divergences of a local action canceled by a nonlocal measure}
\author{Alfio Bonanno}
\email{alfio.bonanno@inaf.it}%
\affiliation{INAF, Osservatorio Astrofisico di Catania, via S. Sofia 78, 95123 Catania, Italy}
\affiliation{INFN, Sezione di Catania, via S. Sofia 64, 95123 Catania, Italy}
\author{Oleg Melichev}
\email{melichev@proton.me}%
\email{oleg.melichev@ct.infn.it}%
\affiliation{INFN, Sezione di Catania, via S. Sofia 64, 95123 Catania, Italy}%
\author{Les\polishl{}aw Rachwa\polishl{}}
\email{grzerach@gmail.com}%
\affiliation{Institute of Physics, University of Bras\'{i}lia,
Bras\'{i}lia, 70910-900, DF, Brazil}

\date{December 29, 2026}

\newcommand{\letterabstract}{
We construct a nonlocal functional measure that makes local scalar theories with arbitrary polynomial potentials ultraviolet finite at every loop order, even for nonrenormalizable interactions.
The classical action and tree
amplitudes remain unchanged.
The measure, represented by auxiliary fields, enforces the classical equations in the hard limit.
These fields cancel UV divergences within each graph topology without tuning counterterms.
In four- and six-dimensional \(\phi^4\) theories, one-loop running matches the local theory at low momenta and is power suppressed at high momenta.

}
\begin{abstract}
\letterabstract
\end{abstract}
\maketitle

In quantum field theories, UV divergences are removed in two different ways.
In renormalizable theories, a finite number of counterterms suffices, and the couplings then depend on the renormalization scale.
Nonrenormalizable interactions, Einstein gravity among them \cite{tHooft:1974toh, Goroff:1985sz}, require infinitely many counterterms in perturbation theory, and are predictive only as effective field theories at low energies \cite{Donoghue:1994dn}.
The usual remedies change the classical action: higher derivatives \cite{Stelle:1976gc} or nonlocal form factors \cite{Krasnikov:1987yj, Kuzmin:1989sp, Tomboulis:1997gg, Biswas:2011ar, Modesto:2011kw, Biswas:2013cha, Koshelev:2017ebj, Koshelev:2020fok, Koshelev:2025pxg} suppress the propagators at high momenta, and a quartic vertex that falls off fast enough at large momenta makes a scalar theory finite at all loops \cite{Calisto:2026}.
A quantum theory, however, is specified by both the action and the functional measure \cite{Kuntz:2026mit}.
Can a suitable choice of the measure alone render a nonrenormalizable theory ultraviolet finite while preserving its classical dynamics?

We show that it can.
With the action, its classical solutions and its tree amplitudes fixed, a nonlocal functional measure, determined by a single form factor, removes all ultraviolet divergences of a local scalar theory with a polynomial potential, at every loop order and without counterterms.
This holds whenever the form factor grows fast enough at large momenta, independently of its exact shape.

The construction is suggested by nonlocal theories.
Consider a local two-derivative Euclidean action $S[\phi]$ with the equation of motion $E\equiv\d S/\d\phi$, and the nonlocal action
\be \label{intro_I}
I[\phi] = S[\phi] + \int E\,F\,E \, , \qquad
F = \frac{e^{2\om} - 1}{2z} \, ,
\ee
where $F$ is the form factor, $z\equiv-\Box$, and $\om = \om(z/\Mstar^2)$ is an entire function with $\om(0) = 0$ and $e^{2\om}\simeq c\,(z/\Mstar^2)^{q+1}$ as $z\to+\infty$, with constant $c > 0$ and $q \geq 0$;
$\Mstar$ is the nonlocality scale.
We will use, as an example, $2\om(x) = \Ein(x^{q+1} + x)$, where $\Ein(u) = \int_0^udt\,(1 - e^{-t})/t$, and $x = z/\Mstar^2$.
The two actions are related by a perturbative field redefinition \cite{Anselmi:2006yh}, so their tree amplitudes coincide \cite{Dona:2015tra, Calcagni:2021ljs}.
Their loops do not: the propagator $e^{-2\om}/z$ of $I$ falls like $z^{-(q+2)}$, and for $q > d - 2$ all graphs of $I$ with two or more loops have negative superficial degree of divergence, even when $S$ is nonrenormalizable \cite{Kuzmin:1989sp, Tomboulis:1997gg, Modesto:2011kw, Modesto:2017sdr}.
Since field redefinitions do not change the S-matrix \cite{Chisholm:1961tha, Kamefuchi:1961sb, Cohen:2024fak}, the difference is carried by their Jacobian, which, unlike that of a local map \cite{tHooft:1974toh, Arzt:1993gz}, does not drop out in dimensional regularization.

Taking the original action $S[\phi]$, we equip it with a nonlocal measure that removes its UV divergences.
We give the following two constructions of such a measure.
In the first one, it is the product of the Jacobians of two nonlocal field redefinitions.
We verify the cancellation of divergences at one loop and, for the stationary value of the effective action, at two loops; the two-loop analysis will be presented elsewhere.
On shell, the cancellation of higher-order divergences follows from the equivalence with the second construction (Appendix \ref{app:MG}).
In the second one, an equivalent measure is generated by auxiliary fields with explicit Feynman rules, and we prove that the theory is UV finite in $d$ dimensions for $2q + 4 > d$ and a mass $m > 0$, for each graph of the local theory and at every loop order.
The two constructions have perturbatively the same zero-source functional integral and differ in their choice of interpolating field.
As an illustration, we study $\phi^4$ theory with a nonlocal measure, in the renormalizable case $d=4$ and in the nonrenormalizable case $d=6$: the couplings run as in the local theory below $\Mstar$, and their running is power suppressed above it.
Lastly, we comment on what carries over to gauge fields and gravity.

We work in Euclidean perturbation theory, with $\int_k\equiv\int d^dk/(2\pi)^d$; dimensional regularization, $d\to d - 2\epsilon$, is used only for the local reference theory and for the first construction, and $\Pole$ denotes the UV pole part.

\ptitle{Measure ghosts.}
In our first construction, we let $S = \int[\frac12\phi z\phi + V(\phi)]$, with a polynomial $V$ without derivatives, so that $E = z\phi + V'$ and the Hessian is $H\equiv\d E/\d\phi = z + V''$.
A map $T(\phi) = \phi + \cO(E)$ with $S[T(\phi)] = I[\phi]$ exists \cite{Anselmi:2006yh} order by order in the coupling, with entire kernels.
Changing the integration variable of the partition function $\int\!\cD\phi\;e^{-I[\phi]}$ to $\hat\phi = T(\phi)$, and exponentiating the Jacobian $\cN\equiv\d T^{-1}/\d\hat\phi$ with Grassmann fields $\bar\eta$, $\eta$, the \emph{measure ghosts}, we have only rewritten the theory $I$.
We now modify the measure by adding a second Grassmann pair $\tb$, $\theta$, and obtain
\bear \label{Z_MG}
&Z_{\rm MG}[J] = \int\!\cD\hat\phi\,\cD\bar\eta\,\cD\eta\,\cD\tb\,\cD\theta \\
&\times\exp\expl-S[\hat\phi] - \bar\eta\,\cN(\hat\phi)\,\eta - \tb\,\cK(T^{-1}(\hat\phi))\,\theta + J\hat\phi\expr \, ,
\eear
where the operator of the second pair is
\be \label{K_def}
\cK(\phi)\equiv H(\phi) + \frac1{2F} \, ,
\ee
and we have replaced the transformed source $JT^{-1}(\hat\phi)$ by $J\hat\phi$, which changes only the off-shell Green functions.
We assume that $\om'(0)\neq0$ and $\om(x) > 0$ for $x > 0$, so that $F$ is positive at real Euclidean momenta.
The action $S[\hat\phi]$ is local, and all nonlocality now sits in the measure $\det\cN\,\det \cK$.

Without the second pair, \eqref{Z_MG} is the theory $I$ written in the variable $\hat\phi$, and it has the same observables, since these are invariant under perturbatively invertible nonlocal field redefinitions \cite{Cohen:2024fak}; the UV divergences are, of course, not observable.
However, if the S-matrix computed in one frame requires only one counterterm (\eg, as massless $\phi^4$ in $d = 4$ at one loop), it is natural to expect a similar situation in the other frame.
This creates the following puzzle.
Since the graphs of $I$ with two or more loops are superficially convergent for $q\ge d - 2$, the divergent diagrams of the local action $S$ beyond one loop should be canceled, in on-shell quantities and up to one-loop subdivergences, by those of the measure ghosts, \emph{independently of the exact shape of $\om$}, even though both $T$ and $\cN$ depend on it in a cumbersome way.

Let $D_d\equiv\Pole\frac12\Tr\log H$ be the one-loop pole of $S$ with the ordinary measure.
At a classical stationary point, the Hessian of $I$ is $H(1 + 2FH)$, so the measure ghosts add $\frac12\Tr\log(1 + 2FH)$, whose pole is also $D_d$ since \eqref{G1_scalar} is finite up to a constant, and the pole of $I$ is $2D_d$.
The second pair contributes $-2D_d$ and removes it; its determinant, $\det \cK\propto\det(1 + 2FH)$, is the Jacobian of the explicit change of variable $\phi\to\tilde\phi\equiv\phi + 2FE(\phi)$.
The same classical action thus admits quantizations with very different UV behavior.
Unlike the ``mimetic killer'' terms quadratic in $E$ \cite{Calcagni:2023goc}, the pair needs no tuning.
Together, the two pairs give $\det(\cK\cN)$, which is, up to a constant, the Jacobian of the map $\hat\phi\to\tilde\phi$, so the measure is flat in $\tilde\phi$, and \eqref{Z_MG} is the theory of the second construction with the source coupled to $\hat\phi$.

\ptitle{Auxiliary-field representation.}

In our second construction,
we use the Hubbard--Stratonovich (HS) transformation \cite{Stratonovich:1957, Hubbard:1959ub} to rewrite the second factor of $e^{-I} = e^{-S} e^{-\int EFE}$ via an auxiliary bosonic field $\chi$ as $\int\cD\chi\,e^{-\frac14\chi F^{-1}\chi - i\chi E}$, up to a constant.
The field $\chi$ multiplies the equation of motion, like a Lagrange multiplier \cite{Metaxas:2006, Metaxas:2026} or the response field of Martin, Siggia and Rose \cite{Martin:1973zz}, with a Gaussian weight that fades at large momenta relative to the kinetic term.
We keep the second Grassmann pair of the first construction, with the same operator $\cK$ of \eqref{K_def}, as a function of $\phi$, and define the theory by the action
\be \label{A_theta}
\cA = S[\phi] + i\,\chi E(\phi) + \tfrac14\,\chi F^{-1}\chi + \tb\,\cK(\phi)\,\theta \, ,
\ee
with the source term $J(\phi + i\chi)$.
The determinant of the pair, $\det \cK\propto\det(1 + 2FH)$, removes the one-loop term that $\chi$ alone leaves.
Without the pair, integrating out $\chi$ gives back $I$ with the ordinary measure, which diverges at one loop; with the pair, the same integral gives the action of nonlocal regularization (Appendix \ref{app:MG}).

In the variables $\chk\equiv\phi + i\chi$ and $\chi$, the action reads
\bear \label{A_local}
\cA ={}& S[\chk] + \tfrac12\,\chi\Dc^{-1}\chi + \tb\,\Dc^{-1}\theta \\
&+ \big[U(\chk,\chi) - V(\chk)\big] + \tb\,V''(\chk - i\chi)\,\theta \, ,
\eear
with
\be \label{Dchi}
\Dc\equiv\frac{1 - e^{-2\om}}z = \frac1z - \rho \, , \qquad
\rho\equiv\frac{e^{-2\om}}z \, ,
\ee
where $U = V(\phi) + i\chi V'(\phi)$ at $\phi = \chk - i\chi$, and the bracket starts at the order $\chi^2$.
In terms of $\Dc$, $\cK = \Dc^{-1} + V''$.
The field $\chk$ carries the local action $S$ and the propagator $1/z$, and the source couples to it.
The auxiliary fields have the entire propagator $\Dc$, so at tree level they describe no particles, and they vanish on the classical solutions.
Indeed, $\cK$ is invertible order by order in $V''$, so the Grassmann equations give $\theta = \tb = 0$.
Varying \eqref{A_theta} with respect to $\chi$ gives $\chi = -2iFE(\phi)$, and varying with respect to $\phi$ then gives $(1 + 2HF)E = 0$.
Since $1 + 2HF = e^{2\om} + 2V''F$ is also invertible order by order in $V''$, every perturbative solution has $E = 0$ and $\chi = 0$.
Every vertex with auxiliary legs has at least two of them, so the tree amplitudes of $\chk$ are those of $S$.
The form factor enters only the propagators, and nothing is tuned.
Integrating out the auxiliary fields at fixed $\chk$ leaves the weight $e^{-S[\chk] + J\chk}$ of the local theory, times a factor $\mu[\chk]$, the nonlocal measure.
The leading term of $\log\mu$ is, up to a constant, $\frac12\Tr\log\big(1 + \Dc V''(\chk)\big)$. Restoring the factors of $\hbar$, it is of order $\hbar^0$, by the same count of auxiliary legs, while the action enters as $S/\hbar$.

The action \eqref{A_local} produces divergent diagrams, with the vertices generated by $S[\chk]$.
\emph{Their hard parts, which contain all UV divergences, cancel exactly against those of the auxiliary fields at every loop order}, as we shall prove shortly.
The remaining graphs are those of nonlocal regularization \cite{Moffat:1990jj, Evens:1990wf, Kleppe:1991rv}, with $e^{-2\om}$ as the square of the smearing operator.
Kleppe and Woodard obtain these graphs by eliminating the shadow fields at tree level, or by omitting the closed loops of shadow lines \cite{Kleppe:1991rv}; here this rule follows from the integrals over the auxiliary fields.
Unlike there, the classical action stays local.
To our knowledge, this is the first construction in which a nonlocal measure alone makes a local theory, nonrenormalizable ones included, UV finite.

\ptitle{The cancellation at one loop.}

On a background $\chk$, with vanishing $\chi$, the bosonic Hessian of \eqref{A_local} is diagonal, with the entries $H$ and $\cK$ of \eqref{K_def}, and the Grassmann operator is also $\cK$, so
\bear \label{G1_scalar}
\G^{(1)} &= \underbrace{\tfrac12\Tr\log H}_{\d\chk} + \underbrace{\tfrac12\Tr\log \cK}_{\d\chi} - \underbrace{\Tr\log \cK}_{\d\tb,\,\d\theta} \\
&= \tfrac12\Tr\log H - \tfrac12\Tr\log\cK \, ,
\eear
\ie\ $-\frac12\Tr\log(1 + (2FH)^{-1})$, whose argument differs from one by a term that falls like $z^{-(q+1)}$.
To first order in $V''$, the difference is $\frac12\int V''$ times $\int_k\big[\frac1{k^2} - \Dc(k)\big] = \int_k\rho(k)$, an integral that converges for $2q + 4 > d$.
This subtraction has the form of a Pauli--Villars regularization \cite{Pauli:1949zm}, with one difference: at $V'' = 0$, the inverse of the subtracted operator is the entire function $\Dc$, which has no pole.
It therefore describes no particle at tree level, and as long as $\Mstar$ stays finite, no UV counterterm is needed in any dimension below $2q + 4$, apart from a field-independent constant.
For $V = \l\phi^4/4!$, the theory generates the finite mass shift $\d m^2 = \frac\l2\int_k\rho$.
A massless $\chk$ then requires the bare mass $\mu^2 = -\d m^2 + \cO(\l^2)$ in $V$: one finite condition on a parameter of the potential, which we impose in the $\phi^4$ examples.

\ptitle{All hard loops cancel.}
In the hard limit, $k\gg\Mstar$, the terms containing $F^{-1}$ become negligible.
Without them, $\chi$ imposes $E(\phi) = J$, the Grassmann determinant cancels the Jacobian \cite{Parisi:1979ka, Gozzi:1989bf}, and \eqref{A_theta} becomes the action of Metaxas, in which all loops of $\phi$ cancel \cite{Metaxas:2006, Metaxas:2026}.
However, the hard limit does not hold when only some of the loop momenta are large, so we show the cancellation graph by graph.

In the variables $(\phi,\chi)$ of \eqref{A_theta}, the propagators are
\be \label{props}
\langle\phi\phi\rangle = \rho \, , \quad
\langle\phi\chi\rangle = -i\Dc \, , \quad
\langle\chi\chi\rangle = \langle\theta\tb\rangle = \Dc \, .
\ee

We call the line $\rho$ \emph{soft} and the others \emph{hard}, whatever their momenta.
We denote the vertices from $V$, $i\chi V'$ and $\tb V''\theta$ by V, R and G, respectively.

Consider a loop of $r$ hard lines in any graph.
Mark the $\chi$ leg of each R and the $\tb$ leg of each G.
Each hard line needs at least one mark at its ends.
The $r$ vertices can supply at most $r$ marks, so each supplies exactly one and each line uses exactly one.
This excludes both V and $\chi\chi$ on the loop.

\begin{figure}[t]
\includegraphics[width=\columnwidth]{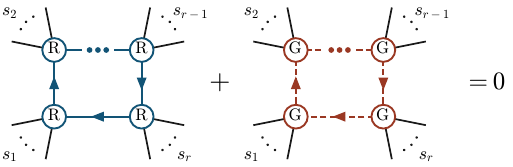}
\caption{\label{fig:exchange}
The two possible hard loops in an $n$-point graph.
The arrows run from $\chi$ to $\phi$ (solid) or from $\tb$ to $\theta$ (dashed).
At vertex $j$, the same $s_j$ scalar legs attach to the rest of the graph.
The two terms cancel at fixed momenta.}
\end{figure}

Direct each line from its marked end.
Each vertex now has one incoming and one outgoing line.
If we reach a vertex G, all subsequent vertices must also be G, since $\tb$ contracts only with $\theta$.
Thus there are just the two possibilities in figure \ref{fig:exchange}.
All other legs at these vertices are $\phi$.

Assign to each vertex of the loop the propagator of its outgoing hard line, so that each loop propagator is counted once.
Consider vertex $j$, with $s\equiv s_j$ legs $\phi$ outside the loop.
At G, the loop uses the legs $\tb$ and $\theta$, and the $s$ legs $\phi$ come from the term $V^{(s+2)}\phi^s/s!$ of $V''$, so the coefficient is $v_s\equiv V^{(s+2)}/s!$.
At R, the loop uses $\chi$ and any one of the legs $\phi$ in the term $V^{(s+2)}\phi^{s+1}/(s + 1)!$ of $V'$, and these $s + 1$ choices give the same coefficient $v_s$.
Including the propagators, we find
\be \label{RG_vertex}
\underbrace{(-iv_s)(-i\Dc)}_{\rm R} = -v_s\Dc = \underbrace{(-v_s)\Dc}_{\rm G} \, .
\ee
For instance, in the four-point bubble of $\l\phi^4/4!$ theory, $v_2 = \l/2$ and the two external legs at a vertex attach in two ways, so both sides become $-\l\Dc$.
The closed Grassmann loop supplies one extra minus sign, so the two loops in figure \ref{fig:exchange} cancel, with the rest of the graph and all momenta unchanged.
Each of the two loops may diverge, so we add their integrands, at the same momenta, before integrating.

Each vertex of a hard loop has only one mark, and hence only one outgoing line, so two hard loops that share a vertex follow the same lines from there on and coincide.
Each hard loop can thus be of either type independently of the others, and all terms with a hard loop cancel.

\ptitle{UV finiteness at every loop order.}
Consider any connected graph with $L$ loops that survives the cancellation.
Its hard lines form a forest, \ie\ they contain no closed loop.
Add soft lines one at a time, each joining two disconnected pieces, until all vertices are connected.
The resulting \emph{spanning tree} contains every hard line.
Of the $N - 1 + L$ lines of a connected graph on $N$ vertices, the tree uses $N - 1$, leaving precisely $L$ soft lines outside it.

Choose their momenta $k_1,\dots,k_L$ as the independent loop momenta.
Momentum conservation fixes all momenta in the tree.
For $m > 0$, with $z = k^2$ replaced by $k^2 + m^2$ also inside $\om$, the soft and hard propagators, $\rho = e^{-2\om}/z$ and $\Dc = 1/z - \rho$, are positive and therefore at most $1/z\le1/m^2$.
The vertices contain no derivatives, so the integrand is bounded by a constant times the product of the $L$ soft propagators outside the tree, one per integration variable.
Each falls as $|k_j|^{-(2q+4)}$ and is integrable for $2q + 4 > d$.
The same bound covers nested and overlapping subgraphs.

\emph{Hence, for $2q + 4 > d$, a polynomial potential and a mass $m > 0$, every correlator of $\chk$  is a sum of absolutely convergent integrals, at every loop order and off shell, with no regulator and no subtraction.}
Power counting with Weinberg's theorem \cite{Weinberg:1959nj, Hahn:1968} gives the same result (Appendix \ref{app:proof}).

For $m = 0$, the UV counting is unchanged, but infrared convergence requires a separate analysis (Appendix \ref{app:run}).

\ptitle{$\phi^4$ in four dimensions.}

\begin{figure}[t]
\includegraphics[width=0.95\columnwidth]{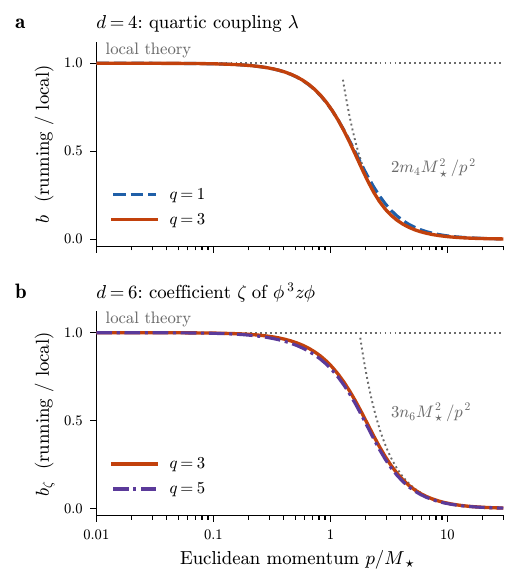}%
\caption{\label{fig:running}One-loop running in units of the local beta functions, for $2\om = \Ein(x^{q+1} + x)$. (a) $d = 4$: the shape function $b$ of \eqref{beta_MOM}. (b) $d = 6$: the shape function $b_\zeta$ of the coefficient $\zeta$ of $\phi^3z\phi/6$. Dotted lines: the local theory (horizontal) and the behavior at $p\gg\Mstar$ for $q = 3$ (falling); $m_4$ is defined in \eqref{b_large} and $n_6$ in Appendix \ref{app:run}.}
\end{figure}

For $V = \l\phi^4/4!$ in $d = 4$ and $q\ge1$, the minimal-subtraction beta functions vanish, yet the four-point function depends on momentum.
Let $\l(p)$ be the one-particle-irreducible four-point function of $\chk$ at the symmetric Euclidean point, with all three channel invariants equal to $p^2 > 0$.
These are the kinematics of momentum subtraction (MOM) \cite{Celmaster:1979km}, but no subtraction is needed, since $\l(p)$ is finite.
Expanding \eqref{G1_scalar} to second order in $V''$, we obtain
\bear \label{lam_p}
&\l(p) = \l - \tfrac32\l^2\,\cB(p) \, , \\
&\cB(p) = \int_k\biggl[\frac1{k^2(k + p)^2} - \Dc(k)\,\Dc(k + p)\biggr] \, ,
\eear
where the second term removes the hard loop of figure \ref{fig:exchange}, leaving $\rho\rho$, $\rho\Dc$ and $\Dc\rho$, each UV finite (Appendix \ref{app:proof}, \eqref{forest}).
The MOM beta function is then
\be \label{beta_MOM}
\bMOM\equiv p\frac{d\l(p)}{dp} = \frac{3\l^2}{16\pi^2}\,b(p/\Mstar) \, ,
\ee
where the shape function $b$ is shown in figure \ref{fig:running}(a).
For $p\ll\Mstar$, $16\pi^2\cB = \log(\Mstar^2/p^2) + \text{const}$ to leading order, so $b\to1$ and we recover the local running.
At Euclidean $p\gg\Mstar$, $\cB\simeq\frac2{p^2}\int_k\rho$, so
\be \label{b_large}
b\simeq\frac{2m_4\Mstar^2}{p^2} \, , \qquad
m_4\equiv\int_0^\infty dx\,e^{-2\om(x)} \, .
\ee
Thus $\l(p)$ approaches the coupling in the action from below.

For $\l > 0$, the one-loop renormalization group improvement has no Euclidean Landau pole, as in the scalar model of \cite{Green:2021fqft}.
Replacing both $\l(p)$ and $\l$ in \eqref{beta_MOM} by the improved coupling $\l_{\rm RG}(p)$, with $\l_{\rm RG}(\infty) = \l$, we obtain
\be \label{lam_RG}
\l_{\rm RG}(p) = \frac{\l}{1 + \frac32\l\,\cB(p)} \, ,
\ee
with $\cB(p) > 0$, since $0 < \Dc < 1/z$ by \eqref{Dchi}.
If the coupling is fixed instead at a finite momentum $p_0$, a finite positive $\l$ requires $\frac32\l_{\rm RG}(p_0)\,\cB(p_0) < 1$; a similar bound was found in \cite{Wagner:2026fjx}.
Whether the Landau pole is absent beyond this approximation is open.
At two loops, the effective potential at small field reproduces the combination $\b_2 - 4\g_2 = -6$ of the local beta function and anomalous dimension (Appendix \ref{app:run}).

\ptitle{$\phi^4$ in six dimensions.}
In $d = 6$, local $\phi^4$ theory is nonrenormalizable: already at one loop, it requires two new couplings, multiplying $\phi^3z\phi/6$ and $\phi^6/720$.
In \eqref{A_theta}, neither is an input, and for $q\ge2$ both one-loop coefficients are finite and computable.
At energies well below $\Mstar$, one-loop matching to the local theory in modified minimal subtraction at the scale $\Mstar$ gives a finite shift of $\l$ and
\be \label{matching}
\zeta = -\frac{k_B}{12}\frac{\l^2}{(4\pi)^3} \, , \qquad
\l_6 = -\Big(\frac{45}4 + \frac{15}2k_V\Big)\frac{\l^3}{(4\pi)^3} \, ,
\ee
where the numbers $k_B$ and $k_V$ are integrals over the form factor, coming from the one-loop bubble and the one-loop effective potential, respectively (Appendix \ref{app:run}).
At this order and in this basis, only the combination $\l_6 - 20\,\l\zeta$ is invariant under field redefinitions, but it still depends on the form factor: for that of figure \ref{fig:running}, it equals $-8.41$ for $q = 3$ and $-8.66$ for $q = 5$, in units of $\l^3/(4\pi)^3$.
To study the running, we define $\zeta(p)$ at external momentum $p$ and $\l_6(M)$ on a constant background that gives the field a mass $M$ (Appendix \ref{app:run}).
Below $\Mstar$, both run as in the local theory; above $\Mstar$, their running is power suppressed (figures \ref{fig:running}(b) and \ref{fig:pot1}).

\ptitle{Discussion.}
A nonlocal functional measure alone makes a local scalar theory with a polynomial potential UV finite at every loop order.
Our two constructions of this measure are equivalent on shell: for $m > 0$, they have the same S-matrix at every loop order, as shown in Appendix \ref{app:MG} under the assumptions stated there.
The condition $2q + 4 > d$ depends only on the asymptotic growth of $F$, whereas the finite low-energy constants depend on its full shape.
At high Euclidean momenta, the measure suppresses quantum fluctuations by progressively enforcing the classical equations of motion.
At low momenta, we recover the logarithmic running of the local theory.

At finite $\Mstar$, this is not a regularization but rather a  quantization of the same classical action that differs from the standard one already at one loop.
Its equivalence to a nonlocal action with the ordinary measure is established perturbatively, around the trivial vacuum $\phi = 0$ (Appendix \ref{app:MG}).
Beyond perturbation theory, the map $T$ of the first construction need not be one-to-one, and the two constructions may then differ \cite{Criado:2024nlc}.
Kleppe and Woodard already viewed nonlocal regularization, which has the same graphs, as a noncanonical quantization of the local field equations \cite{Kleppe:1991rv}; see also \cite{Ball:1993zy}.

Our proof is Euclidean;
Lorentzian amplitudes are defined by continuing the external momenta.
At any finite order of perturbation theory in \eqref{A_local}, with the mass included in $\om$, only the physical propagator of $\chk$ has a pole.
We therefore expect the cutting rules of \cite{Kleppe:1991rv, Pius:2016jsl, Briscese:2018oyx, Koshelev:2021orf} to imply perturbative unitarity, although we have not proved it.
However, resumming a mass in the potential or expanding about a background can give the auxiliary propagators complex poles \cite{Koshelev:2020fok, Tokareva:2024sct, Koshelev:2025hdj} and, above a threshold, timelike poles (Appendix \ref{app:run}); radiative corrections can also produce complex poles \cite{Shapiro:2015uxa}.
Their Lorentzian interpretation and causality at the scale $\Mstar$ \cite{Jain:2003ed, Buoninfante:2024ibt} remain open.

UV finiteness does not imply naturalness \cite{Farina:2013mla}.
In four dimensions, $\d m^2 = \l m_4\Mstar^2/(32\pi^2)$, so keeping a scalar much lighter than $\Mstar$ may require an adjustment of its bare mass.
The measure leaves the tree amplitudes unchanged, so partial waves can still grow with energy.
In six dimensions, the tree $s$-wave of $\phi^4$ theory violates the unitarity bound $|{\rm Re}\,a_0|\le1/2$ above $E_* = 8\sqrt6\,\pi\l^{-1/2}$ \cite{Soldate:1986mk, Chivukula:2003kq}.
This may call for a resummation of the expansion in inverse powers of the cutoff \cite{Shaposhnikov:2023hdc}, or form factors in the effective action \cite{Draper:2020bop}.

The extension to gauge fields and gravity is not immediate.
For pure Einstein gravity, the hard limit of the HS representation of $S + E\cdot FE$ gives a Lagrange-multiplier theory, which has no loops beyond one \cite{Brandt:2018lbe, Brandt:2019ymg, McKeon:2025rmq, Brandt:2026rqg}.
When only some of the loop momenta are large, however, the scalar proof does not apply, because the metric dependence of $F$ requires the normalization $(\det F)^{-1/2}$ and generates vertices that can remain unsuppressed.
Moreover, gauge directions need not be zero modes of the Hessian off shell \cite{McKeon:2024psy}, and the measure itself must be diffeomorphism invariant \cite{Bonanno:2025xdg}.
Whether a suitable functional measure can render Einstein gravity UV finite while preserving its classical action and gauge symmetry remains an open question.

\ptitle{Acknowledgments.}
O.M. is grateful to Kevin Falls, Leonardo Modesto, Alexey Koshelev, Alexander Ochirov, Anna Tokareva, and especially Pavel Novichkov for insightful discussions and suggestions. A.B. and O.M. thank Dario Zappal\`a for very helpful conversations.
The results of this Letter were presented at an INFN meeting at the Specola Vaticana.
The large language models Claude and ChatGPT were used for literature search, brainstorming, derivations, checks, figures, and drafting the text.
The authors take full responsibility for the content.
This work was supported in part by a grant of access to OpenAI models through the ChatGPT for Academic Researchers program.
Access to Claude was provided through the Claude Team plan for scientists.

\appendix
\setcounter{secnumdepth}{1}%

\section{\label{app:MG}Relation between the two constructions}

Here we show that the two constructions have the same S-matrix.
We first construct the map $T$ of the measure ghosts, then integrate out the auxiliary fields, and finally compare the two functional integrals in the same variable $\phi$.

\ptitle{Nonlocal map.}
Following \cite{Anselmi:2006yh}, we look for a map $T(\phi) = \phi + \Xm(\phi)E(\phi)$, with an unknown kernel $\Xm$, such that $S[T(\phi)] = I[\phi]$.
With $v\equiv\Xm E$, this means $S[\phi + v] - S[\phi] = \int E\,F\,E$.
Expanding $S$ around $\phi$ with the integral remainder gives $S[\phi + v] = S[\phi] + E\,v + v\,\cQ\,v$, where $\cQ\equiv\int_0^1ds\,(1 - s)\,H(\phi + sv)$.
We substitute $v = \Xm E$ and compare with $\int E\,F\,E$.
Only the symmetric part of $\Xm$, with ${\rm sym}\,X\equiv\frac12(X + X^t)$, contributes to the term $E\,\Xm\,E$.
It is therefore sufficient that
\be \label{mg:master}
{\rm sym}\,\Xm + \Xm^t\cQ\,\Xm = F \, .
\ee
At zeroth order in the coupling, $\cQ = z/2$, and \eqref{mg:master} is solved by $\Xm_0 = (e^{\om} - 1)/z$, so the linear part of the map is $e^{\om}\phi$.
Indeed, \eqref{mg:master} then reads $(1 + z\Xm_0)^2 = 1 + 2zF = e^{2\om}$, and we take the root for which $\Xm_0$ vanishes at $F = 0$.
At order $j$ in the coupling, the terms linear in $\Xm_j$ combine into ${\rm sym}[(1 + z\Xm_0)\Xm_j] = {\rm sym}(e^{\om}\Xm_j)$.
Hence \eqref{mg:master} fixes the symmetric part of $e^{\om}\Xm_j$ in terms of the lower orders, and we set its antisymmetric part to zero.
At first order in $V$, where $\cQ_1$ denotes the first-order part of $\cQ$, this gives $\Xm_1 = -e^{-\om}\Xm_0\,\cQ_1\Xm_0$, and hence
\bear \label{mg:T1}
T(\phi) ={}& e^{\om}\phi + \Xm_0V'(\phi) \\
&- e^{-\om}\Xm_0\big[\cQ_1\,(e^{\om} - 1)\phi\big] + \cO(V^2) \, , \\
\cQ_1\equiv{}&\int_0^1ds\,(1 - s)\,V''\big(\phi + s\,(e^{\om} - 1)\phi\big) \, ,
\eear
which, since $\cN = \d T^{-1}/\d\hat\phi$, also fixes the vertices of the measure ghosts at this order.
The map is not unique.
Without the second pair, the theory $I[\phi]$ and its form in the variable $\hat\phi$ are equivalent order by order in dimensional regularization, if the counterterms are transformed together with the field.
When $I$ is renormalized with the counterterms $\d I[\phi]$, those of the theory in the variable $\hat\phi$ are $\d I[T^{-1}(\hat\phi)]$.

\ptitle{The nonlocal action with the ordinary measure.}
We now integrate out the auxiliary fields of the second construction and find which nonlocal action, with the ordinary measure, describes the same theory.
At fixed $\phi$, the integral over $\chi$ in \eqref{A_theta}, with the source $J(\phi + i\chi)$, is Gaussian.
Completing the square gives the exponent $-S - (E - J)F(E - J) + J\phi$.
This equals $-I[\phi] + J\tilde\phi - JFJ$, with $\tilde\phi\equiv\phi + 2FE(\phi)$.
The linear part of this map is $e^{2\om}\phi$, so the map is perturbatively invertible.
The Grassmann integral gives $\det\cK$.
Since $\d\tilde\phi/\d\phi = 1 + 2FH = 2F\cK$ and $F$ is field independent, this is the Jacobian of the map, up to a constant.
In the variable $\tilde\phi$ the measure is therefore flat, and
\bear \label{em:Itilde}
&Z[J] = e^{-JFJ}\int\cD\tilde\phi\;e^{-\tilde I[\tilde\phi] + J\tilde\phi} \, , \\
&\tilde I[\tilde\phi] = \operatorname*{ext}_\phi\Big[S[\phi] + \tfrac14(\tilde\phi - \phi)F^{-1}(\tilde\phi - \phi)\Big] \, ,
\eear
where the bracket is stationary in $\phi$ at $\tilde\phi = \phi + 2FE(\phi)$, and equals $I[\phi]$ there.
Expanding around $\phi = \tilde\phi$, $\tilde I = S - E(1 + 2FH)^{-1}FE + \cO(E^3)$.
At tree level, the total exponent is extremized over $\tilde\phi$ as well.
This gives $\tilde\phi = \phi + 2FJ$, and the exponent becomes $-S[\phi] + J\phi$, so the tree-level Green functions of $\chk$ are those of $S$, also off shell.

With $u\equiv e^{-2\om}\tilde\phi$ and $s\equiv\phi - u$, the bracket of \eqref{em:Itilde} equals $\frac12u\rho^{-1}u + \frac12s\Dc^{-1}s + \int V(u + s)$, the scalar shadow-field action of \cite{Kleppe:1991rv} with $e^{-2\om}$ as the square of the smearing operator.
Taking the extremum over $s$ at fixed $u$ eliminates the shadow field at tree level.
Here this elimination is not imposed: it follows exactly from the integrals over $\chi$ and over the Grassmann pair, which supplies the Jacobian of the change of variable to $\tilde\phi$.
Hence the connected Green functions of $\chk$ are those of $u$ in the reduced action, up to the factors $e^{2\om}$ on the external legs and the term $-JFJ$, which contributes only to the two-point function.
In the variable $\tilde\phi$, the propagator of $\tilde I$ is $e^{2\om}/z$, which does not fall off; this is why finiteness is proven in the variables of \eqref{A_theta} and \eqref{A_local}.

\ptitle{On-shell equivalence of the two constructions.}
Let $m > 0$, with the mass included in $\om$.
We assume that the amplitudes, also with the insertions that appear below, can be continued from Euclidean momenta to an isolated one-particle pole.
We write both constructions as integrals over $\phi$.
In \eqref{Z_MG}, we return to the variable $\phi = T^{-1}(\hat\phi)$.
Then $S[\hat\phi] = I[\phi]$, and since $\cD\phi = \cD\hat\phi\,\det\cN$, the measure ghosts are absorbed.
In the second construction, we use the integral over $\chi$ found above.
Up to constants,
\bear \label{mg:two}
Z_{\rm MG}[J] &= \int\cD\phi\,\det\cK\,e^{-I[\phi] + JT(\phi)} \, , \\
Z[J] &= e^{-JFJ}\int\cD\phi\,\det\cK\,e^{-I[\phi] + J\tilde\phi} \, .
\eear
At $J = 0$ the two integrals coincide perturbatively: the constructions differ only in the field coupled to the source, and in the factor $e^{-JFJ}$.
Their common weight is the flat measure in $\tilde\phi$ with the action $\tilde I$ of \eqref{em:Itilde}.
We now differentiate $\tilde I$ with respect to $\tilde\phi$.
The bracket in \eqref{em:Itilde} is stationary in $\phi$, so only its explicit dependence on $\tilde\phi$ contributes, and $\d\tilde I/\d\tilde\phi = \frac12F^{-1}(\tilde\phi - \phi) = E(\phi)$.
With $T(\phi) = \phi + \Xm E$, the two interpolating fields are thus related by
\be \label{mg:fields}
\hat\phi = \tilde\phi + (\Xm - 2F)\,\frac{\d\tilde I}{\d\tilde\phi} \, ,
\ee
\ie\ they differ by a term proportional to the field equation of their common action.
The kernels of $\Xm$ and $F$ are entire, so this term introduces no new poles.
A correlator of $\hat\phi$ therefore has a one-particle pole in an external momentum only through graphs in which this momentum flows through a single full propagator of $\tilde\phi$.
Integrating by parts, the field equation in \eqref{mg:fields} gives terms in which $\hat\phi$ and another external leg join in one operator with entire kernels, which have no one-particle pole in the momentum of $\hat\phi$ alone, and a composite operator, which comes from the field dependence of $\Xm$.
This operator can create one particle, with an amplitude that does not depend on the rest of the graph.
At the pole, each external leg $\hat\phi$ equals a leg $\tilde\phi$ times the same constant $R$, with $R = 1 + \cO(\hbar)$.
The residue of the two-point function then acquires the factor $R^2$.
The LSZ formula divides each leg by the square root of this residue, so $R$ cancels.
The term $-JFJ$ adds only an entire function to the two-point function.
Hence the two constructions have the same pole mass and the same S-matrix at every loop order, although their off-shell Green functions differ.
These steps hold in dimensional regularization for kernels with an expansion in powers at large momenta, as in our example, where $R$ may contain UV poles.
Since the second construction is finite for $2q + 4 > d$, the S-matrix of the first is then finite as well.

\section{\label{app:proof}The auxiliary-field theory}
This appendix gives the details of the finiteness proof in the main text.

\ptitle{Assumptions and form factor.}
We assume that $\om$ is real on the real axis, with $\om'(0)\neq0$, $\om(x) > 0$ for $x > 0$, and $e^{2\om}\simeq c\,x^{q+1}$ as $x\to+\infty$.
The proof in the main text uses only $\om > 0$ and this asymptotic behavior.
All statements are perturbative: the functional integrals are defined by their Wick expansions.
The main text shows order by order in $V''$ that the auxiliary fields vanish on the classical solutions.
For real Euclidean fields this also holds exactly: whenever $V'' > -c_0\Mstar^2$, every solution of the field equations of \eqref{A_theta} has $E = 0$ and $\chi = 0$.
The reason is that $1 + 2HF = 2\cK F$ and $\cK\ge c_0\Mstar^2 + V''$, with $c_0\equiv\inf_{x > 0}x/(1 - e^{-2\om(x)}) > 0$.
Since $F$ and $\cK$ are then positive, $(1 + 2HF)E = 2\cK FE = 0$ gives $E = 0$.

In the examples we use $2\om(x) = \Ein(x^{q+1} + x)$ with odd $q$, for which $e^{2\om}\simeq e^{\g_E}x^{q+1}$ at large real $x$ and $\om'(0) = \frac12$.

\begin{figure}[t]
\includegraphics[width=\columnwidth]{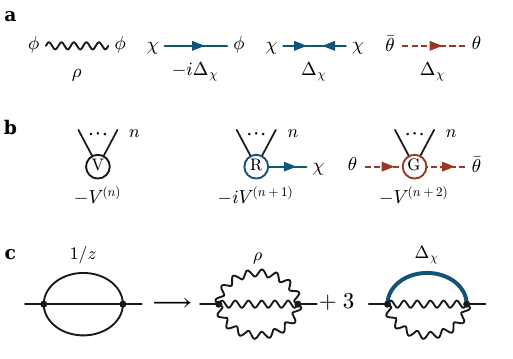}
\caption{\label{fig:rules}Feynman rules. (a) Lines. (b) Vertices with $n$ legs $\phi$, for the potential $V$. (c) The sunset of the local theory and its surviving terms: wavy lines are soft, and the thick line is the hard line $\Dc$, which can be any of the three.}
\end{figure}

\ptitle{Feynman rules.}
Figure \ref{fig:rules} shows the lines \eqref{props} and the vertices of \eqref{A_theta}.
As usual, every closed Grassmann loop gives an additional factor $-1$.
As an example, panel (c) shows the terms of the sunset that survive the cancellation when the external legs are $\chk$.
At most one of its three lines is hard, and each term has weight one, by the forest formula \eqref{forest}.

With $(\phi,\chi)^t = \sB\,(\chk,\chi)^t$ and $\sB = \begin{pmatrix}1&-i\\0&1\end{pmatrix}$, a vertex acquires a factor $\sB^{-1}$ on each leg, and a propagator matrix $\cP$ in the variables $(\chk,\chi)$ becomes $\sB\cP\sB^t$, so the factors cancel at both ends of every line.
Hence the sum over the field labels of a graph is the same in both sets of variables; in those of \eqref{A_local}, the propagators \eqref{props} become $\langle\chk\chk\rangle = \rho + \Dc = 1/z$, $\langle\chk\chi\rangle = 0$ and $\langle\chi\chi\rangle = \Dc$.
An external leg $\chk$ contracts only with $\phi$, with the propagator $1/z$, since $\langle\chk\chi\rangle = 0$.
This is an identity between Wick expansions, in which the vertices are numbered; no deformation of the integration contour of $\chk$ is used.
Because of the numbering, the types of the vertices can be summed at fixed contractions, and the cancellation of the main text involves no symmetry factors.

\ptitle{A fermionic symmetry.}
Here we show that $\langle\chi\rangle = 0$ for every source $J$, which the main text uses for the one-particle-irreducible functions.
For any symmetric, field-independent kernel $F$, the action \eqref{A_theta} is invariant under the Grassmann-odd transformation
\be \label{em:Q}
Q\phi = \theta \, , \qquad
Q\chi = i\theta \, , \qquad
Q\tb = -i\chi \, , \qquad
Q\theta = 0 \, ,
\ee
acting from the left.
It also leaves $\chk = \phi + i\chi$ invariant, and hence the source term.
The variations of $S$ and $i\chi E$ cancel up to $i\chi H\theta$.
This term and the variation of $\frac14\chi F^{-1}\chi$ cancel against that of $\tb\cK\theta$.
The term with $V'''$ vanishes because $\theta(x)^2 = 0$.
This change of variables has unit Jacobian, since the variation of each field does not contain that field.
The average of any $Q$-variation therefore vanishes.
Applied to $\tb X[\chk]$, this gives $\langle\chi\,X[\chk]\rangle = 0$ for every functional $X$ of $\chk$.
In particular, $\langle\chi\rangle = 0$ for every source $J$, so the one-particle-irreducible functions of $\chk$ are the sums of the one-particle-irreducible graphs with external legs $\chk$, as used in the main text.
Indeed, since the mean of $\chi$ vanishes when $\chi$ has no source, the Legendre transform in $\chk$ alone equals the full one at vanishing auxiliary means.
The symmetry holds for every such kernel, also when the loops diverge, so it does not by itself imply finiteness.

\ptitle{The forest formula.}
We now find the weight of each graph that survives the cancellation of the hard loops.
Let $G$ be a graph of the local theory with labeled legs and with external legs $\chk$ only.
In the variables of \eqref{A_theta}, on the background $\phi = \chk$, $\chi = 0$, the external legs are derivatives of the vertices with respect to the background and do not change their types.
Relative to the vertex $-V^{(n)}$ of the local theory, a vertex V has the weight $1$ and a vertex R the weight $i$ for each choice of its leg $\chi$, and the lines are $\rho$, $-i\Dc$ and $\Dc$ \eqref{props}.
After the cancellation, the hard lines form a forest.
No vertex G is left: its legs $\tb$ and $\theta$ can only be connected by Grassmann lines, which are all hard and, without external Grassmann legs, form closed loops.
Consider a tree of the forest.
Take a vertex at its end, attached by a single hard line, and sum over its two types, V and R.
If the line ends on a leg $\phi$ of the neighboring vertex, only R contributes, with weight $i(-i) = 1$.
This is because a vertex V has no leg $\chi$, and a line $\phi\phi$ would be soft.
If it ends on a leg $\chi$, V and R contribute $i(-i) = 1$ and $i^2 = -1$, which add up to zero.
The end vertex can therefore be removed without changing the weight or the choices at the other vertices.
Repeating this step, we reduce each tree to a single vertex without $\chi$, which has weight one.
Hence every forest occurs with the weight one, and the internal lines of $G$ enter through
\be \label{forest}
\prod_{e\in G}\frac1{k_e^2}\;\longrightarrow\sum_{\substack{\sh\subseteq G\\ \sh\ \text{a forest}}}\ \prod_{e\in\sh}\Dc(k_e)\prod_{e\notin\sh}\rho(k_e) \, ,
\ee
where the sum runs over the sets $\sh$ of lines of $G$ that contain no closed loop, the empty set included.
The sum over the labeled contractions restores the symmetry factor.
In words, each line of the local graph becomes hard or soft, and the only restriction is that the hard lines form no loop.
For $m > 0$, the same shift of $z$ is understood.
As a check, \eqref{forest} agrees through four loops with the perturbative expansion of the exact zero-dimensional integral of \eqref{A_theta} with a cubic and a quartic coupling and with the source.

\ptitle{Power counting.}
The forest formula also gives the convergence by power counting.
In a surviving graph, the hard lines of a subgraph are a subset of a forest, so they contain no loop.
Consider a subgraph with $\ell$ loops, $n_s$ soft and $n_h$ hard lines.
Removing its soft lines one by one leaves a forest, and each removal reduces the number of loops by at most one, so $\ell\le n_s$.
At large momentum, $\rho$ falls like $k^{-2(q+2)}$ and $\Dc$ like $k^{-2}$.
The subgraph's UV degree is
\be \label{deg_scalar}
\dg = d\,\ell - 2(q + 2)\,n_s - 2n_h\le(d - 2q - 4)\,\ell - 2n_h \, ,
\ee
negative for every subgraph with a loop when $2q + 4 > d$.
Absolute convergence then follows also from Weinberg's theorem \cite{Weinberg:1959nj, Hahn:1968}, without the bound of the main text.
At $2q + 4 = d$, a soft tadpole gives a logarithmic divergence, so the condition is sharp.
The sunset graph illustrates the argument in the main text.
Any two of the three internal lines form a loop.
Hence at least two are soft, and we can integrate over their momenta $k_1$ and $k_2$.
The third line carries $p - k_1 - k_2$, with $p$ the external momentum, and for $m > 0$ its propagator stays bounded even when $k_1$ and $k_2$ are large and nearly opposite.
Field-independent terms, such as the vacuum energy, are excluded.

\section{\label{app:run}Running and the effective potential}
This appendix derives the results quoted in the main text for $\phi^4$ theory.
We first discuss the mass and the infrared.
We then compute the four-point function and the effective potential at one loop, and test the two-loop potential against the local renormalization group.

\ptitle{Mass and infrared behavior.}
Adding $\frac12m^2\phi^2$ to $V$ instead of shifting $z$ defines a different massive theory.
The auxiliary propagator becomes $\Dc/(1 + m^2\Dc)$.
It has no poles on the Euclidean axis, but it can develop complex poles and, in our example with odd $q$ and above a form-factor-dependent threshold, timelike poles.
The same applies on a constant background $\bar\phi$, with $m^2\to M^2{}\equiv V''(\bar\phi)\ge0$.
 The four- and six-dimensional examples use the massless theory with the mass condition imposed order by order.
The UV degrees do not change.
However, $\rho\simeq1/z$ at small $z$, so absolute convergence needs the power counting for massless lines \cite{Lowenstein:1975ps}.
With the mass condition imposed at each order, we expect infrared convergence at nonexceptional momenta, but we have not proved it.
The quantities that we compute are explicit convergent integrals, at the symmetric point, at zero momentum in $d = 6$, or on a background with $M^2 > 0$.

\ptitle{The bubble.}
For the momentum expansions of this appendix, we assume in addition that $|d^je^{-2\om}/dx^j|\le C_jx^{-q-1-j}$ as $x\to+\infty$ for the derivatives used, as for the example; the finiteness theorem does not need this.
We expand \eqref{G1_scalar} to second order in $V'' = \frac\l2\chk^2$.
This gives $-\frac14\Tr[z^{-1}V''z^{-1}V''] + \frac14\Tr[\Dc V''\Dc V'']$, and hence the four-point function $\G_4 = \l - \frac{\l^2}2[\cB(p_s) + \cB(p_t) + \cB(p_u)]$, with the channel momenta $p_s$, $p_t$ and $p_u$.
At the symmetric point it reduces to \eqref{lam_p}.
The one-loop self-energy is a tadpole, removed by the mass condition.
Substituting $\Dc = \frac1z - \rho$\ and changing $k\to-k - p$ in one of the two terms linear in $\rho$, we obtain
\be \label{em:B}
\cB(p) = 2\int_k\frac{\rho(k)}{(k + p)^2} - \int_k\rho(k)\,\rho(k + p) \, .
\ee

\ptitle{Four dimensions.}
To obtain $b(p)$, we first average over the angles.
The average of $(k + p)^{-2}$ is $1/\max(k^2,p^2)$.
In units $\Mstar = 1$ and with $A(y)\equiv\int_0^ydz\,e^{-2\om}$, we find
\be \label{em:b}
b(p) = \frac{2A(p^2)}{p^2} + 16\pi^2\frac{d}{d\log p^2}\int_k\rho(k)\,\rho(k + p) \, .
\ee
Restoring $\Mstar$, at small $p$ we recover the logarithm of the local bubble, since $\Dc$ is regular at zero momentum.
At large $p$, the first term of \eqref{em:b} gives \eqref{b_large}, and the second falls like $(p/\Mstar)^{-2(q+2)}$.
The constants for the example are given in table \ref{tab:q}.

\begin{table}[t]
\begin{tabular}{lccc}
\toprule
$d = 4$ & $q = 1$ & $q = 3$ & $q = 5$ \\
\midrule
$m_4$ & $0.9557$ & $0.7426$ & $0.7085$ \\
\midrule
$d = 6$ & & $q = 3$ & $q = 5$ \\
\midrule
$n_6$ & & $1.0487$ & $0.9686$ \\
$k_B$ & & $1.3025$ & $1.4045$ \\
$k_V$ & & $-0.0895$ & $-0.0327$ \\
\bottomrule
\end{tabular}
\caption{\label{tab:q}Constants of the one-loop results for $2\om = \Ein(x^{q+1} + x)$.}
\end{table}

\begin{figure}[t]
\includegraphics[width=\columnwidth]{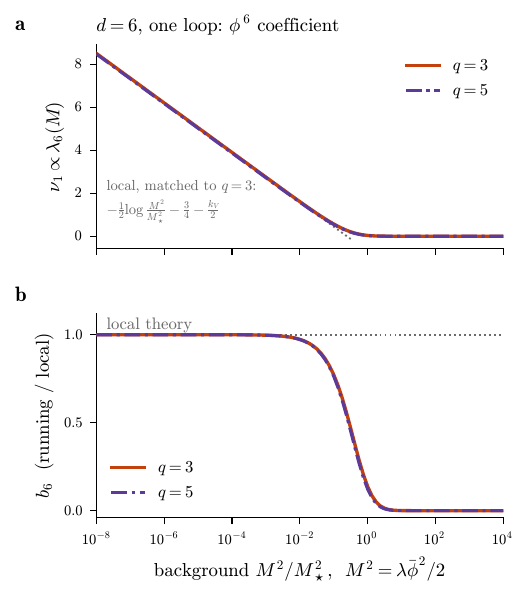}
\caption{\label{fig:pot1}Running of $\l_6$ from the one-loop potential in $d = 6$ on a constant background, $M^2 = \l\bar\phi^2/2$, for $q = 3$ and $5$. (a) $\nu_1 = (4\pi)^3\partial^3V_1/\partial(M^2)^3$, proportional to $\l_6(M)$, with the prediction of the local theory (dotted), whose coupling $\l_6$ is fixed by the matching \eqref{matching} for $q = 3$. (b) $b_6 = -2M^2\partial\nu_1/\partial M^2$, the running of $\l_6$ in units of the local beta function.}
\end{figure}

\ptitle{Six dimensions.}
The coupling $\l$ has the mass dimension $-2$ and does not run at one loop in minimal subtraction.
Instead, the one-loop poles of the local theory require two further terms in its action,
\bear \label{zeta_l6}
&\D S = \int\biggl[\frac\zeta6\,\phi^3z\phi + \frac{\l_6}{720}\,\phi^6\biggr] \, , \\
&\b_\zeta = -\frac{\l^2}{6(4\pi)^3} \, , \qquad
\b_6 = -\frac{15\l^3}{(4\pi)^3} \, ,
\eear
whose couplings $\zeta$ and $\l_6$ run with these beta functions in minimal subtraction.
We now define both couplings through quantities that we can compute.
We extract $\zeta(p)\equiv[\G_4(p) - \G_4(0)]/(3p^2)$ at the symmetric point, where the derivative vertex contributes $3\zeta p^2$.
Indeed, at this point the squared external momenta add up to $3p^2$.
To extract $\l_6$, we use a constant background with $M^2\equiv\frac\l2\bar\phi^2$ and define $\l_6(M)\equiv15\l^3\,\partial^3V_{\rm eff}/\partial(M^2)^3$.
With $e\equiv e^{-2\om(x)}$, $\hat\D\equiv(1 - e)/x$ and $n_6\equiv\int_0^\infty dx\,e^{-2\om}(2 - e^{-2\om})$, the expansion of \eqref{em:B} at small momentum is
\be \label{em:B6}
(4\pi)^3\cB(p) = \frac{n_6}2\Mstar^2 + \frac{p^2}6\biggl[\log\frac{p^2}{\Mstar^2} - \frac83 + k_B\biggr] + \dots \, ,
\ee
up to terms of order $p^4/\Mstar^2$, with $k_B\equiv\int_0^\infty dx\,x^3[\hat\D'(x)^2 - (1 + x)^{-4}]$.
For the constant term, note that at $p = 0$ the integrand of \eqref{lam_p} is $e(2 - e)/z^2$, and that in $d = 6$ the integral over $k$ is $\int dz\,z^2/[2(4\pi)^3]$, which gives the term $n_6\Mstar^2/2$.
In \eqref{lam_p}, the constant term of \eqref{em:B6} gives the finite threshold correction $\G_4(0) - \l = -3n_6\l^2\Mstar^2/[4(4\pi)^3]$, and the terms proportional to $p^2$ give, up to corrections of order $p^2/\Mstar^2$ in the bracket,
\be \label{em:zetap}
\zeta(p) = -\frac{\l^2}{12(4\pi)^3}\biggl[\log\frac{p^2}{\Mstar^2} - \frac83 + k_B\biggr] \, .
\ee
In the local theory, modified minimal subtraction at the scale $\Mstar$ gives the same logarithm and the same $-\frac83$, with the coupling $\zeta$ in place of the term with $k_B$.
Comparing the two, we obtain the first relation in \eqref{matching}.
At $p\gg\Mstar$, $\G_4(p)$ returns to $\l$, since $(4\pi)^3\cB\simeq\Mstar^4p^{-2}\int_0^\infty dx\,x\,e$.
The subtraction $\cB(0)$ then dominates $\zeta(p)$, and the shape function $b_\zeta\equiv(p\,d\zeta/dp)/\b_\zeta$, shown in figure \ref{fig:running}(b), behaves as $b_\zeta\simeq3n_6\Mstar^2/p^2$.
We now turn to $\l_6$.
On a constant background, with the mass condition, the one-loop potential is
\bear \label{em:V1}
(4\pi)^3V_1 ={}& {-}\frac{n_6}8\Mstar^2M^4 - \frac{M^6}{12}\biggl[\log\frac{M^2}{\Mstar^2} - \frac13 + k_V\biggr] \\
&- \frac14\int_0^\infty dz\,z^2\,R_4\big(M^2\Dc\big) \, ,
\eear
with $R_4(Y)\equiv\log(1 + Y) - Y + \frac{Y^2}2 - \frac{Y^3}3$ and
\be \label{em:kV}
k_V\equiv\int_0^1\frac{dx}x(1 - e)^3 - \int_1^\infty\frac{dx}x\big[1 - (1 - e)^3\big] \, .
\ee
The term proportional to $M^4$ reproduces the same threshold correction.
To derive \eqref{em:V1}, we start from $(4\pi)^3V_1 = \frac14\int_0^\infty dz\,z^2\big[\log(1 + M^2/z) - \log(1 + M^2\Dc) - M^2\rho\big]$, where the last term is the mass condition, and separate the terms up to third order in $M^2\Dc$, with a common cutoff.
At $M\ll\Mstar$, the last term of \eqref{em:V1} is suppressed by $M^2/\Mstar^2$, and differentiating the others three times with respect to $M^2$ we obtain, up to corrections of order $M^2/\Mstar^2$ in the bracket,
\be \label{em:l6M}
\l_6(M) = -\frac{15\l^3}{2(4\pi)^3}\biggl[\log\frac{M^2}{\Mstar^2} + \frac32 + k_V\biggr] \, .
\ee
The constant is $\frac{11}6 - \frac13 = \frac32$, since $\partial_t^3(t^3\log t) = 6\log t + 11$.
The local theory, subtracted in the same way, gives the same logarithm with $\l_6$ in place of the constant terms, hence the second relation in \eqref{matching}.
The logarithms in \eqref{em:zetap} and \eqref{em:l6M} reproduce the beta functions \eqref{zeta_l6} of the local theory.
Under $\phi\to\phi + a\phi^3$, the action $S$ changes to first order in $a$ by $a\int\phi^3z\phi + \frac{a\l}6\int\phi^6$, which gives the shifts $6a$ of $\zeta$ and $120\,a\l$ of $\l_6$.
The coefficient $\zeta$ is an off-shell quantity: by these shifts, only $\l_6 - 20\,\l\zeta = -\big(\frac{45}4 + \frac{15}2k_V - \frac53k_B\big)\l^3/(4\pi)^3$ is independent of field redefinitions at this order in the basis of \eqref{zeta_l6}.
These are the matching relations and the invariant quoted in the main text.

\ptitle{Two loops.}
We first derive an expression for the two-loop potential that holds in any dimension $d > 2$ with $2q + 4 > d$.
We then evaluate it in four dimensions.
Let us take $V = \l\phi^4/4!$ and the same constant background $\bar\phi$.
The propagators have the form \eqref{props} with
\bear \label{sm:propsbg}
\Dc&\to\Gt\equiv\frac\Dc{1 + M^2\Dc} \, , \\
\rho&\to\dG\equiv\frac1{z + M^2} - \Gt \, ,
\eear
where $\dG = (2F)^{-1}\Gt/(z + M^2)$ falls like $z^{-(q+2)}$.
The interactions have the form of \eqref{A_theta}, with $\phi$ replaced by the fluctuation $f$ and $V$ by $gf^3/6 + \l f^4/24$, where $g = \l\bar\phi$ and $g^2 = 2\l M^2$.
Let us write $t\equiv M^2$ and $\cC(t)\equiv\int_k\dG(k)$, which is finite for $2q+4>d$.
The derivative with respect to $t$ of the one-loop determinant term is $\cC(t)/2$.
The mass term in the potential gives $\m_1^2 t/\l$, where $\m_1^2=-\l\cC(0)/2$ is the one-loop adjustment of the bare mass.
Hence the one-loop potential satisfies $\partial_t V_1=[\cC(t)-\cC(0)]/2$.

With $\mathbb S[a,b,c] = \int_k\int_la(k)\,b(l)\,c(k + l)$, the graphs with an all-hard loop cancel as in the main text, here on the background, and the remaining field labels sum as in \eqref{forest}.
In the figure-eight, which has the coefficient $\l/8$, both lines must be soft.
In the sunset, which has the coefficient $-g^2/12 = -\l M^2/6$, at most one line can be hard, and it can be any of the three.
The one-loop mass insertion adds $\m_1^2\,\cC(t)/2 = -\l\,\cC(0)\,\cC(t)/4$.
Together with the figure-eight, it forms a square.
Up to a field-independent constant and the mass adjustment at two loops, which is infrared finite for $d > 3$, we obtain
\bear \label{sm:V2}
V_2 ={}& \frac\l8\big(\cC(M^2) - \cC(0)\big)^2 \\
&- \frac{\l M^2}6\,\big(3\,\mathbb S[\Gt,\dG,\dG] + \mathbb S[\dG,\dG,\dG]\big) \, .
\eear
In four dimensions, the derivative of the figure-eight contribution alone diverges logarithmically in the infrared as $t\to0$.
With the mass insertion it is proportional to $[\cC(t)-\cC(0)]\cC'(t)$ and vanishes as $\cO(t\log^2(t/\Mstar^2))$.

We evaluate the derivatives of \eqref{sm:V2} numerically in Euclidean momentum space, differentiating the propagators before the integration.
We now set $d = 4$ and define $\n_1^{(4)}\equiv16\pi^2\,\partial^2V_1/\partial(M^2)^2$ and $\n_2^{(4)}\equiv\frac{(16\pi^2)^2}\l\partial^2V_2/\partial(M^2)^2$; here $\n_1^{(4)}$ is not the $\n_1$ of figure \ref{fig:pot1}, which refers to $d = 6$.
In this field normalization, the local theory has $\b = 3\l^2/(16\pi^2) + \b_2\l^3/(16\pi^2)^2$ and $\g = \g_2\l^2/(16\pi^2)^2$.
If the theory below $\Mstar$ is the local $\phi^4$ theory, the renormalization group equation gives, in the small-field limit,
\be \label{sm:RG}
6\biggl[\frac{d\n_2^{(4)}}{d\log M^2} - 3\n_1^{(4)} - \frac34\biggr] = \b_2 - 4\g_2 = -6 \, ,
\ee
with $\b_2 = -\frac{17}3$ and $\g_2 = \frac1{12}$ \cite{Machacek:1984zw, Luo:2002ti}.
In nonlocal regularization, the two-loop renormalization of $\phi^4$ theory in four dimensions and of $\phi^3$ theory in six was carried out in \cite{Kleppe:1993two}.
The value $-6$ also follows directly from \eqref{sm:V2}, without the renormalization group.
Let $L_M\equiv\log(M^2/\Mstar^2)$, and let $\kappa$ be the constant in $16\pi^2\cB(p) = \log(\Mstar^2/p^2) + 1 + \kappa$ at small $p$, which depends on the form factor.
At small field, $\n_1^{(4)} = \frac12(L_M + 1 - \kappa)$, and the first line of \eqref{sm:V2} contributes $\frac14[(L_M + 1 - \kappa)^2 + L_M - \kappa]$ to $\n_2^{(4)}$.
In the two sunsets, one derivative with respect to $M^2$ leaves, up to a term that is finite at small field, an integral over the one-loop bubble on the background.
The logarithm and the constant of this bubble give the contribution $\frac12L_M^2 + (\frac12 - \kappa)L_M$, up to a constant.
Hence $d\n_2^{(4)}/dL_M = \frac32L_M + \frac54 - \frac32\kappa$, so $\kappa$ drops out and the bracket in \eqref{sm:RG} equals $-1$, up to corrections of order $(M^2/\Mstar^2)\log(M^2/\Mstar^2)$.
At $\log(M^2/\Mstar^2) = -20$, the numerical result agrees with $-6$ to within $1.7\cdot10^{-6}$ for $q = 1$, $3$ and $5$.
This is the two-loop check quoted in the main text.\looseness=-1

\raggedright%
\bibliography{letter}

\begin{thebibliography}{65}%
\makeatletter
\providecommand \@ifxundefined [1]{%
 \@ifx{#1\undefined}
}%
\providecommand \@ifnum [1]{%
 \ifnum #1\expandafter \@firstoftwo
 \else \expandafter \@secondoftwo
 \fi
}%
\providecommand \@ifx [1]{%
 \ifx #1\expandafter \@firstoftwo
 \else \expandafter \@secondoftwo
 \fi
}%
\providecommand \natexlab [1]{#1}%
\providecommand \enquote  [1]{``#1''}%
\providecommand \bibnamefont  [1]{#1}%
\providecommand \bibfnamefont [1]{#1}%
\providecommand \citenamefont [1]{#1}%
\providecommand \href@noop [0]{\@secondoftwo}%
\providecommand \href [0]{\begingroup \@sanitize@url \@href}%
\providecommand \@href[1]{\@@startlink{#1}\@@href}%
\providecommand \@@href[1]{\endgroup#1\@@endlink}%
\providecommand \@sanitize@url [0]{\catcode `\\12\catcode `\$12\catcode
  `\&12\catcode `\#12\catcode `\^12\catcode `\_12\catcode `\%12\relax}%
\providecommand \@@startlink[1]{}%
\providecommand \@@endlink[0]{}%
\providecommand \url  [0]{\begingroup\@sanitize@url \@url }%
\providecommand \@url [1]{\endgroup\@href {#1}{\urlprefix }}%
\providecommand \urlprefix  [0]{URL }%
\providecommand \Eprint [0]{\href }%
\providecommand \doibase [0]{https://doi.org/}%
\providecommand \selectlanguage [0]{\@gobble}%
\providecommand \bibinfo  [0]{\@secondoftwo}%
\providecommand \bibfield  [0]{\@secondoftwo}%
\providecommand \translation [1]{[#1]}%
\providecommand \BibitemOpen [0]{}%
\providecommand \bibitemStop [0]{}%
\providecommand \bibitemNoStop [0]{.\EOS\space}%
\providecommand \EOS [0]{\spacefactor3000\relax}%
\providecommand \BibitemShut  [1]{\csname bibitem#1\endcsname}%
\let\auto@bib@innerbib\@empty
\bibitem [{\citenamefont {'t~Hooft}\ and\ \citenamefont
  {Veltman}(1974)}]{tHooft:1974toh}%
  \BibitemOpen
  \bibfield  {author} {\bibinfo {author} {\bibfnamefont {G.}~\bibnamefont
  {'t~Hooft}}\ and\ \bibinfo {author} {\bibfnamefont {M.~J.~G.}\ \bibnamefont
  {Veltman}},\ }\bibfield  {title} {\bibinfo {title} {{One loop divergencies in
  the theory of gravitation}},\ }\href@noop {} {\bibfield  {journal} {\bibinfo
  {journal} {Ann. Inst. H. Poincare A Phys. Theor.}\ }\textbf {\bibinfo
  {volume} {20}},\ \bibinfo {pages} {69} (\bibinfo {year} {1974})}\BibitemShut
  {NoStop}%
\bibitem [{\citenamefont {Goroff}\ and\ \citenamefont
  {Sagnotti}(1985)}]{Goroff:1985sz}%
  \BibitemOpen
  \bibfield  {author} {\bibinfo {author} {\bibfnamefont {M.~H.}\ \bibnamefont
  {Goroff}}\ and\ \bibinfo {author} {\bibfnamefont {A.}~\bibnamefont
  {Sagnotti}},\ }\bibfield  {title} {\bibinfo {title} {{Quantum Gravity at Two
  Loops}},\ }\href {https://doi.org/10.1016/0370-2693(85)91470-4} {\bibfield
  {journal} {\bibinfo  {journal} {Phys. Lett. B}\ }\textbf {\bibinfo {volume}
  {160}},\ \bibinfo {pages} {81} (\bibinfo {year} {1985})}\BibitemShut
  {NoStop}%
\bibitem [{\citenamefont {Donoghue}(1994)}]{Donoghue:1994dn}%
  \BibitemOpen
  \bibfield  {author} {\bibinfo {author} {\bibfnamefont {J.~F.}\ \bibnamefont
  {Donoghue}},\ }\bibfield  {title} {\bibinfo {title} {{General relativity as
  an effective field theory: The leading quantum corrections}},\ }\href
  {https://doi.org/10.1103/PhysRevD.50.3874} {\bibfield  {journal} {\bibinfo
  {journal} {Phys. Rev. D}\ }\textbf {\bibinfo {volume} {50}},\ \bibinfo
  {pages} {3874} (\bibinfo {year} {1994})},\ \Eprint
  {https://arxiv.org/abs/gr-qc/9405057} {arXiv:gr-qc/9405057} \BibitemShut
  {NoStop}%
\bibitem [{\citenamefont {Stelle}(1977)}]{Stelle:1976gc}%
  \BibitemOpen
  \bibfield  {author} {\bibinfo {author} {\bibfnamefont {K.~S.}\ \bibnamefont
  {Stelle}},\ }\bibfield  {title} {\bibinfo {title} {{Renormalization of Higher
  Derivative Quantum Gravity}},\ }\href
  {https://doi.org/10.1103/PhysRevD.16.953} {\bibfield  {journal} {\bibinfo
  {journal} {Phys. Rev. D}\ }\textbf {\bibinfo {volume} {16}},\ \bibinfo
  {pages} {953} (\bibinfo {year} {1977})}\BibitemShut {NoStop}%
\bibitem [{\citenamefont {Krasnikov}(1987)}]{Krasnikov:1987yj}%
  \BibitemOpen
  \bibfield  {author} {\bibinfo {author} {\bibfnamefont {N.~V.}\ \bibnamefont
  {Krasnikov}},\ }\bibfield  {title} {\bibinfo {title} {{Nonlocal gauge
  theories}},\ }\href {https://doi.org/10.1007/BF01017588} {\bibfield
  {journal} {\bibinfo  {journal} {Theor. Math. Phys.}\ }\textbf {\bibinfo
  {volume} {73}},\ \bibinfo {pages} {1184} (\bibinfo {year}
  {1987})}\BibitemShut {NoStop}%
\bibitem [{\citenamefont {Kuzmin}(1989)}]{Kuzmin:1989sp}%
  \BibitemOpen
  \bibfield  {author} {\bibinfo {author} {\bibfnamefont {Y.~V.}\ \bibnamefont
  {Kuzmin}},\ }\bibfield  {title} {\bibinfo {title} {{The convergent nonlocal
  gravitation}},\ }\href@noop {} {\bibfield  {journal} {\bibinfo  {journal}
  {Sov. J. Nucl. Phys.}\ }\textbf {\bibinfo {volume} {50}},\ \bibinfo {pages}
  {1011} (\bibinfo {year} {1989})}\BibitemShut {NoStop}%
\bibitem [{\citenamefont {Tomboulis}(1997)}]{Tomboulis:1997gg}%
  \BibitemOpen
  \bibfield  {author} {\bibinfo {author} {\bibfnamefont {E.~T.}\ \bibnamefont
  {Tomboulis}},\ }\href@noop {} {\bibinfo {title} {{Superrenormalizable gauge
  and gravitational theories}}} (\bibinfo {year} {1997}),\ \Eprint
  {https://arxiv.org/abs/hep-th/9702146} {arXiv:hep-th/9702146} \BibitemShut
  {NoStop}%
\bibitem [{\citenamefont {Biswas}\ \emph {et~al.}(2012)\citenamefont {Biswas},
  \citenamefont {Gerwick}, \citenamefont {Koivisto},\ and\ \citenamefont
  {Mazumdar}}]{Biswas:2011ar}%
  \BibitemOpen
  \bibfield  {author} {\bibinfo {author} {\bibfnamefont {T.}~\bibnamefont
  {Biswas}}, \bibinfo {author} {\bibfnamefont {E.}~\bibnamefont {Gerwick}},
  \bibinfo {author} {\bibfnamefont {T.}~\bibnamefont {Koivisto}},\ and\
  \bibinfo {author} {\bibfnamefont {A.}~\bibnamefont {Mazumdar}},\ }\bibfield
  {title} {\bibinfo {title} {{Towards singularity and ghost free theories of
  gravity}},\ }\href {https://doi.org/10.1103/PhysRevLett.108.031101}
  {\bibfield  {journal} {\bibinfo  {journal} {Phys. Rev. Lett.}\ }\textbf
  {\bibinfo {volume} {108}},\ \bibinfo {pages} {031101} (\bibinfo {year}
  {2012})},\ \Eprint {https://arxiv.org/abs/1110.5249} {arXiv:1110.5249}
  \BibitemShut {NoStop}%
\bibitem [{\citenamefont {Modesto}(2012)}]{Modesto:2011kw}%
  \BibitemOpen
  \bibfield  {author} {\bibinfo {author} {\bibfnamefont {L.}~\bibnamefont
  {Modesto}},\ }\bibfield  {title} {\bibinfo {title} {{Super-renormalizable
  Quantum Gravity}},\ }\href {https://doi.org/10.1103/PhysRevD.86.044005}
  {\bibfield  {journal} {\bibinfo  {journal} {Phys. Rev. D}\ }\textbf {\bibinfo
  {volume} {86}},\ \bibinfo {pages} {044005} (\bibinfo {year} {2012})},\
  \Eprint {https://arxiv.org/abs/1107.2403} {arXiv:1107.2403 [hep-th]}
  \BibitemShut {NoStop}%
\bibitem [{\citenamefont {Biswas}\ \emph {et~al.}(2014)\citenamefont {Biswas},
  \citenamefont {Conroy}, \citenamefont {Koshelev},\ and\ \citenamefont
  {Mazumdar}}]{Biswas:2013cha}%
  \BibitemOpen
  \bibfield  {author} {\bibinfo {author} {\bibfnamefont {T.}~\bibnamefont
  {Biswas}}, \bibinfo {author} {\bibfnamefont {A.}~\bibnamefont {Conroy}},
  \bibinfo {author} {\bibfnamefont {A.~S.}\ \bibnamefont {Koshelev}},\ and\
  \bibinfo {author} {\bibfnamefont {A.}~\bibnamefont {Mazumdar}},\ }\bibfield
  {title} {\bibinfo {title} {{Generalized ghost-free quadratic curvature
  gravity}},\ }\href {https://doi.org/10.1088/0264-9381/31/1/015022} {\bibfield
   {journal} {\bibinfo  {journal} {Class. Quant. Grav.}\ }\textbf {\bibinfo
  {volume} {31}},\ \bibinfo {pages} {015022} (\bibinfo {year} {2014})},\
  \bibinfo {note} {[Erratum: Class.Quant.Grav. 31, 159501 (2014)]},\ \Eprint
  {https://arxiv.org/abs/1308.2319} {arXiv:1308.2319 [hep-th]} \BibitemShut
  {NoStop}%
\bibitem [{\citenamefont {Koshelev}\ \emph {et~al.}(2018)\citenamefont
  {Koshelev}, \citenamefont {Sravan~Kumar}, \citenamefont {Modesto},\ and\
  \citenamefont {Rachwa{\bibl}}}]{Koshelev:2017ebj}%
  \BibitemOpen
  \bibfield  {author} {\bibinfo {author} {\bibfnamefont {A.~S.}\ \bibnamefont
  {Koshelev}}, \bibinfo {author} {\bibfnamefont {K.}~\bibnamefont
  {Sravan~Kumar}}, \bibinfo {author} {\bibfnamefont {L.}~\bibnamefont
  {Modesto}},\ and\ \bibinfo {author} {\bibfnamefont {L.}~\bibnamefont
  {Rachwa{\bibl}}},\ }\bibfield  {title} {\bibinfo {title} {{Finite quantum
  gravity in dS and AdS spacetimes}},\ }\href
  {https://doi.org/10.1103/PhysRevD.98.046007} {\bibfield  {journal} {\bibinfo
  {journal} {Phys. Rev. D}\ }\textbf {\bibinfo {volume} {98}},\ \bibinfo
  {pages} {046007} (\bibinfo {year} {2018})},\ \Eprint
  {https://arxiv.org/abs/1710.07759} {arXiv:1710.07759 [hep-th]} \BibitemShut
  {NoStop}%
\bibitem [{\citenamefont {Koshelev}\ and\ \citenamefont
  {Tokareva}(2020)}]{Koshelev:2020fok}%
  \BibitemOpen
  \bibfield  {author} {\bibinfo {author} {\bibfnamefont {A.~S.}\ \bibnamefont
  {Koshelev}}\ and\ \bibinfo {author} {\bibfnamefont {A.}~\bibnamefont
  {Tokareva}},\ }\bibfield  {title} {\bibinfo {title} {{Non-local self-healing
  of Higgs inflation}},\ }\href {https://doi.org/10.1103/PhysRevD.102.123518}
  {\bibfield  {journal} {\bibinfo  {journal} {Phys. Rev. D}\ }\textbf {\bibinfo
  {volume} {102}},\ \bibinfo {pages} {123518} (\bibinfo {year} {2020})},\
  \Eprint {https://arxiv.org/abs/2006.06641} {arXiv:2006.06641 [hep-th]}
  \BibitemShut {NoStop}%
\bibitem [{\citenamefont {Koshelev}\ \emph {et~al.}(2026)\citenamefont
  {Koshelev}, \citenamefont {Melichev},\ and\ \citenamefont
  {Rachwa{\bibl}}}]{Koshelev:2025pxg}%
  \BibitemOpen
  \bibfield  {author} {\bibinfo {author} {\bibfnamefont {A.~S.}\ \bibnamefont
  {Koshelev}}, \bibinfo {author} {\bibfnamefont {O.}~\bibnamefont {Melichev}},\
  and\ \bibinfo {author} {\bibfnamefont {L.}~\bibnamefont {Rachwa{\bibl}}},\
  }\bibfield  {title} {\bibinfo {title} {{Cancellation of UV divergences in
  ghost-free infinite derivative gravity}},\ }\href
  {https://doi.org/10.1007/JHEP10(2026)070} {\bibfield  {journal} {\bibinfo
  {journal} {JHEP}\ }\textbf {\bibinfo {volume} {2026}}\bibfield  {number}
  {\bibinfo  {number} { (10)},\ \bibinfo {pages} {070}},\ }\Eprint
  {https://arxiv.org/abs/2512.18006} {arXiv:2512.18006 [hep-th]} \BibitemShut
  {NoStop}%
\bibitem [{\citenamefont {Calisto}\ and\ \citenamefont
  {Cheung}(2026)}]{Calisto:2026}%
  \BibitemOpen
  \bibfield  {author} {\bibinfo {author} {\bibfnamefont {F.}~\bibnamefont
  {Calisto}}\ and\ \bibinfo {author} {\bibfnamefont {C.}~\bibnamefont
  {Cheung}},\ }\href@noop {} {\bibinfo {title} {{An Ultraviolet Finite Theory
  of Scalars}}} (\bibinfo {year} {2026}),\ \Eprint
  {https://arxiv.org/abs/2606.26450} {arXiv:2606.26450 [hep-ph]} \BibitemShut
  {NoStop}%
\bibitem [{\citenamefont {{I. Kuntz and A. Malagi}}(2026)}]{Kuntz:2026mit}%
  \BibitemOpen
  \bibfield  {author} {\bibinfo {author} {\bibnamefont {{I. Kuntz and A.
  Malagi}}},\ }\href@noop {} {\bibinfo {title} {{Killing for symmetry:
  Constructing functional measures in quantum field theory}}} (\bibinfo {year}
  {2026}),\ \Eprint {https://arxiv.org/abs/2612.20228} {arXiv:2612.20228
  [hep-th]} \BibitemShut {NoStop}%
\bibitem [{\citenamefont {Anselmi}(2007)}]{Anselmi:2006yh}%
  \BibitemOpen
  \bibfield  {author} {\bibinfo {author} {\bibfnamefont {D.}~\bibnamefont
  {Anselmi}},\ }\bibfield  {title} {\bibinfo {title} {{Renormalization and
  causality violations in classical gravity coupled with quantum matter}},\
  }\href {https://doi.org/10.1088/1126-6708/2007/01/062} {\bibfield  {journal}
  {\bibinfo  {journal} {JHEP}\ }\textbf {\bibinfo {volume} {2007}}\bibfield
  {number} {\bibinfo  {number} { (01)},\ \bibinfo {pages} {062}},\ }\Eprint
  {https://arxiv.org/abs/hep-th/0605205} {arXiv:hep-th/0605205} \BibitemShut
  {NoStop}%
\bibitem [{\citenamefont {Don{\`a}}\ \emph {et~al.}(2015)\citenamefont
  {Don{\`a}}, \citenamefont {Giaccari}, \citenamefont {Modesto}, \citenamefont
  {Rachwa{\bibl}},\ and\ \citenamefont {Zhu}}]{Dona:2015tra}%
  \BibitemOpen
  \bibfield  {author} {\bibinfo {author} {\bibfnamefont {P.}~\bibnamefont
  {Don{\`a}}}, \bibinfo {author} {\bibfnamefont {S.}~\bibnamefont {Giaccari}},
  \bibinfo {author} {\bibfnamefont {L.}~\bibnamefont {Modesto}}, \bibinfo
  {author} {\bibfnamefont {L.}~\bibnamefont {Rachwa{\bibl}}},\ and\ \bibinfo
  {author} {\bibfnamefont {Y.}~\bibnamefont {Zhu}},\ }\bibfield  {title}
  {\bibinfo {title} {{Scattering amplitudes in super-renormalizable gravity}},\
  }\href {https://doi.org/10.1007/JHEP08(2015)038} {\bibfield  {journal}
  {\bibinfo  {journal} {JHEP}\ }\textbf {\bibinfo {volume} {2015}}\bibfield
  {number} {\bibinfo  {number} { (08)},\ \bibinfo {pages} {038}},\ }\Eprint
  {https://arxiv.org/abs/1506.04589} {arXiv:1506.04589 [hep-th]} \BibitemShut
  {NoStop}%
\bibitem [{\citenamefont {Modesto}\ and\ \citenamefont
  {Calcagni}(2021)}]{Calcagni:2021ljs}%
  \BibitemOpen
  \bibfield  {author} {\bibinfo {author} {\bibfnamefont {L.}~\bibnamefont
  {Modesto}}\ and\ \bibinfo {author} {\bibfnamefont {G.}~\bibnamefont
  {Calcagni}},\ }\bibfield  {title} {\bibinfo {title} {{Tree-level scattering
  amplitudes in nonlocal field theories}},\ }\href@noop {} {\bibfield
  {journal} {\bibinfo  {journal} {JHEP}\ }\textbf {\bibinfo {volume}
  {2021}}\bibfield  {number} {\bibinfo  {number} { (10)},\ \bibinfo {pages}
  {169}},\ }\Eprint {https://arxiv.org/abs/2107.04558} {arXiv:2107.04558
  [hep-th]} \BibitemShut {NoStop}%
\bibitem [{\citenamefont {Modesto}\ and\ \citenamefont
  {Rachwa{\bibl}}(2017)}]{Modesto:2017sdr}%
  \BibitemOpen
  \bibfield  {author} {\bibinfo {author} {\bibfnamefont {L.}~\bibnamefont
  {Modesto}}\ and\ \bibinfo {author} {\bibfnamefont {L.}~\bibnamefont
  {Rachwa{\bibl}}},\ }\bibfield  {title} {\bibinfo {title} {{Nonlocal quantum
  gravity: A review}},\ }\href {https://doi.org/10.1142/S0218271817300208}
  {\bibfield  {journal} {\bibinfo  {journal} {Int. J. Mod. Phys. D}\ }\textbf
  {\bibinfo {volume} {26}},\ \bibinfo {pages} {1730020} (\bibinfo {year}
  {2017})}\BibitemShut {NoStop}%
\bibitem [{\citenamefont {Chisholm}(1961)}]{Chisholm:1961tha}%
  \BibitemOpen
  \bibfield  {author} {\bibinfo {author} {\bibfnamefont {J.~S.~R.}\
  \bibnamefont {Chisholm}},\ }\bibfield  {title} {\bibinfo {title} {{Change of
  variables in quantum field theories}},\ }\href
  {https://doi.org/10.1016/0029-5582(61)90106-7} {\bibfield  {journal}
  {\bibinfo  {journal} {Nucl. Phys.}\ }\textbf {\bibinfo {volume} {26}},\
  \bibinfo {pages} {469} (\bibinfo {year} {1961})}\BibitemShut {NoStop}%
\bibitem [{\citenamefont {Kamefuchi}\ \emph {et~al.}(1961)\citenamefont
  {Kamefuchi}, \citenamefont {O'Raifeartaigh},\ and\ \citenamefont
  {Salam}}]{Kamefuchi:1961sb}%
  \BibitemOpen
  \bibfield  {author} {\bibinfo {author} {\bibfnamefont {S.}~\bibnamefont
  {Kamefuchi}}, \bibinfo {author} {\bibfnamefont {L.}~\bibnamefont
  {O'Raifeartaigh}},\ and\ \bibinfo {author} {\bibfnamefont {A.}~\bibnamefont
  {Salam}},\ }\bibfield  {title} {\bibinfo {title} {{Change of variables and
  equivalence theorems in quantum field theories}},\ }\href
  {https://doi.org/10.1016/0029-5582(61)90056-6} {\bibfield  {journal}
  {\bibinfo  {journal} {Nucl. Phys.}\ }\textbf {\bibinfo {volume} {28}},\
  \bibinfo {pages} {529} (\bibinfo {year} {1961})}\BibitemShut {NoStop}%
\bibitem [{\citenamefont {Cohen}\ \emph {et~al.}(2025)\citenamefont {Cohen},
  \citenamefont {Forslund},\ and\ \citenamefont {Helset}}]{Cohen:2024fak}%
  \BibitemOpen
  \bibfield  {author} {\bibinfo {author} {\bibfnamefont {T.}~\bibnamefont
  {Cohen}}, \bibinfo {author} {\bibfnamefont {M.}~\bibnamefont {Forslund}},\
  and\ \bibinfo {author} {\bibfnamefont {A.}~\bibnamefont {Helset}},\
  }\bibfield  {title} {\bibinfo {title} {{Field redefinitions can be
  nonlocal}},\ }\href {https://doi.org/10.1007/JHEP10(2025)019} {\bibfield
  {journal} {\bibinfo  {journal} {JHEP}\ }\textbf {\bibinfo {volume}
  {2025}}\bibfield  {number} {\bibinfo  {number} { (10)},\ \bibinfo {pages}
  {019}},\ }\Eprint {https://arxiv.org/abs/2412.12247} {arXiv:2412.12247
  [hep-th]} \BibitemShut {NoStop}%
\bibitem [{\citenamefont {Arzt}(1995)}]{Arzt:1993gz}%
  \BibitemOpen
  \bibfield  {author} {\bibinfo {author} {\bibfnamefont {C.}~\bibnamefont
  {Arzt}},\ }\bibfield  {title} {\bibinfo {title} {{Reduced effective
  Lagrangians}},\ }\href {https://doi.org/10.1016/0370-2693(94)01419-D}
  {\bibfield  {journal} {\bibinfo  {journal} {Phys. Lett. B}\ }\textbf
  {\bibinfo {volume} {342}},\ \bibinfo {pages} {189} (\bibinfo {year}
  {1995})},\ \Eprint {https://arxiv.org/abs/hep-ph/9304230}
  {arXiv:hep-ph/9304230} \BibitemShut {NoStop}%
\bibitem [{\citenamefont {Calcagni}\ \emph {et~al.}(2023)\citenamefont
  {Calcagni}, \citenamefont {Giacchini}, \citenamefont {Modesto}, \citenamefont
  {de~Paula~Netto},\ and\ \citenamefont {Rachwa{\bibl}}}]{Calcagni:2023goc}%
  \BibitemOpen
  \bibfield  {author} {\bibinfo {author} {\bibfnamefont {G.}~\bibnamefont
  {Calcagni}}, \bibinfo {author} {\bibfnamefont {B.~L.}\ \bibnamefont
  {Giacchini}}, \bibinfo {author} {\bibfnamefont {L.}~\bibnamefont {Modesto}},
  \bibinfo {author} {\bibfnamefont {T.}~\bibnamefont {de~Paula~Netto}},\ and\
  \bibinfo {author} {\bibfnamefont {L.}~\bibnamefont {Rachwa{\bibl}}},\
  }\bibfield  {title} {\bibinfo {title} {{Renormalizability of nonlocal quantum
  gravity coupled to matter}},\ }\href
  {https://doi.org/10.1007/JHEP09(2023)034} {\bibfield  {journal} {\bibinfo
  {journal} {JHEP}\ }\textbf {\bibinfo {volume} {2023}}\bibfield  {number}
  {\bibinfo  {number} { (09)},\ \bibinfo {pages} {034}},\ }\Eprint
  {https://arxiv.org/abs/2306.09416} {arXiv:2306.09416 [hep-th]} \BibitemShut
  {NoStop}%
\bibitem [{\citenamefont {Stratonovich}(1957)}]{Stratonovich:1957}%
  \BibitemOpen
  \bibfield  {author} {\bibinfo {author} {\bibfnamefont {R.~L.}\ \bibnamefont
  {Stratonovich}},\ }\bibfield  {title} {\bibinfo {title} {{On a method of
  calculating quantum distribution functions}},\ }\href@noop {} {\bibfield
  {journal} {\bibinfo  {journal} {Dokl. Akad. Nauk SSSR}\ }\textbf {\bibinfo
  {volume} {115}},\ \bibinfo {pages} {1097} (\bibinfo {year} {1957})},\
  \bibinfo {note} {[Sov. Phys. Dokl. \textbf{2}, 416 (1958)]}\BibitemShut
  {NoStop}%
\bibitem [{\citenamefont {Hubbard}(1959)}]{Hubbard:1959ub}%
  \BibitemOpen
  \bibfield  {author} {\bibinfo {author} {\bibfnamefont {J.}~\bibnamefont
  {Hubbard}},\ }\bibfield  {title} {\bibinfo {title} {{Calculation of partition
  functions}},\ }\href {https://doi.org/10.1103/PhysRevLett.3.77} {\bibfield
  {journal} {\bibinfo  {journal} {Phys. Rev. Lett.}\ }\textbf {\bibinfo
  {volume} {3}},\ \bibinfo {pages} {77} (\bibinfo {year} {1959})}\BibitemShut
  {NoStop}%
\bibitem [{\citenamefont {Metaxas}(2007)}]{Metaxas:2006}%
  \BibitemOpen
  \bibfield  {author} {\bibinfo {author} {\bibfnamefont {D.}~\bibnamefont
  {Metaxas}},\ }\bibfield  {title} {\bibinfo {title} {{Quantum-classical
  interactions through the path integral}},\ }\href
  {https://doi.org/10.1103/PhysRevD.75.065023} {\bibfield  {journal} {\bibinfo
  {journal} {Phys. Rev. D}\ }\textbf {\bibinfo {volume} {75}},\ \bibinfo
  {pages} {065023} (\bibinfo {year} {2007})},\ \Eprint
  {https://arxiv.org/abs/hep-th/0607210} {arXiv:hep-th/0607210} \BibitemShut
  {NoStop}%
\bibitem [{\citenamefont {Metaxas}(2026)}]{Metaxas:2026}%
  \BibitemOpen
  \bibfield  {author} {\bibinfo {author} {\bibfnamefont {D.}~\bibnamefont
  {Metaxas}},\ }\href@noop {} {\bibinfo {title} {{Classical interactions in
  quantum field theory}}} (\bibinfo {year} {2026}),\ \Eprint
  {https://arxiv.org/abs/2602.01310} {arXiv:2602.01310 [hep-th]} \BibitemShut
  {NoStop}%
\bibitem [{\citenamefont {Martin}\ \emph {et~al.}(1973)\citenamefont {Martin},
  \citenamefont {Siggia},\ and\ \citenamefont {Rose}}]{Martin:1973zz}%
  \BibitemOpen
  \bibfield  {author} {\bibinfo {author} {\bibfnamefont {P.~C.}\ \bibnamefont
  {Martin}}, \bibinfo {author} {\bibfnamefont {E.~D.}\ \bibnamefont {Siggia}},\
  and\ \bibinfo {author} {\bibfnamefont {H.~A.}\ \bibnamefont {Rose}},\
  }\bibfield  {title} {\bibinfo {title} {{Statistical Dynamics of Classical
  Systems}},\ }\href {https://doi.org/10.1103/PhysRevA.8.423} {\bibfield
  {journal} {\bibinfo  {journal} {Phys. Rev. A}\ }\textbf {\bibinfo {volume}
  {8}},\ \bibinfo {pages} {423} (\bibinfo {year} {1973})}\BibitemShut {NoStop}%
\bibitem [{\citenamefont {Moffat}(1990)}]{Moffat:1990jj}%
  \BibitemOpen
  \bibfield  {author} {\bibinfo {author} {\bibfnamefont {J.~W.}\ \bibnamefont
  {Moffat}},\ }\bibfield  {title} {\bibinfo {title} {{Finite nonlocal gauge
  field theory}},\ }\href {https://doi.org/10.1103/PhysRevD.41.1177} {\bibfield
   {journal} {\bibinfo  {journal} {Phys. Rev. D}\ }\textbf {\bibinfo {volume}
  {41}},\ \bibinfo {pages} {1177} (\bibinfo {year} {1990})}\BibitemShut
  {NoStop}%
\bibitem [{\citenamefont {Evens}\ \emph {et~al.}(1991)\citenamefont {Evens},
  \citenamefont {Moffat}, \citenamefont {Kleppe},\ and\ \citenamefont
  {Woodard}}]{Evens:1990wf}%
  \BibitemOpen
  \bibfield  {author} {\bibinfo {author} {\bibfnamefont {D.}~\bibnamefont
  {Evens}}, \bibinfo {author} {\bibfnamefont {J.~W.}\ \bibnamefont {Moffat}},
  \bibinfo {author} {\bibfnamefont {G.}~\bibnamefont {Kleppe}},\ and\ \bibinfo
  {author} {\bibfnamefont {R.~P.}\ \bibnamefont {Woodard}},\ }\bibfield
  {title} {\bibinfo {title} {{Nonlocal regularizations of gauge theories}},\
  }\href {https://doi.org/10.1103/PhysRevD.43.499} {\bibfield  {journal}
  {\bibinfo  {journal} {Phys. Rev. D}\ }\textbf {\bibinfo {volume} {43}},\
  \bibinfo {pages} {499} (\bibinfo {year} {1991})}\BibitemShut {NoStop}%
\bibitem [{\citenamefont {Kleppe}\ and\ \citenamefont
  {Woodard}(1992)}]{Kleppe:1991rv}%
  \BibitemOpen
  \bibfield  {author} {\bibinfo {author} {\bibfnamefont {G.}~\bibnamefont
  {Kleppe}}\ and\ \bibinfo {author} {\bibfnamefont {R.~P.}\ \bibnamefont
  {Woodard}},\ }\bibfield  {title} {\bibinfo {title} {{Nonlocal Yang-Mills}},\
  }\href {https://doi.org/10.1016/0550-3213(92)90546-N} {\bibfield  {journal}
  {\bibinfo  {journal} {Nucl. Phys. B}\ }\textbf {\bibinfo {volume} {388}},\
  \bibinfo {pages} {81} (\bibinfo {year} {1992})},\ \Eprint
  {https://arxiv.org/abs/hep-th/9203016} {arXiv:hep-th/9203016} \BibitemShut
  {NoStop}%
\bibitem [{\citenamefont {Pauli}\ and\ \citenamefont
  {Villars}(1949)}]{Pauli:1949zm}%
  \BibitemOpen
  \bibfield  {author} {\bibinfo {author} {\bibfnamefont {W.}~\bibnamefont
  {Pauli}}\ and\ \bibinfo {author} {\bibfnamefont {F.}~\bibnamefont
  {Villars}},\ }\bibfield  {title} {\bibinfo {title} {{On the invariant
  regularization in relativistic quantum theory}},\ }\href@noop {} {\bibfield
  {journal} {\bibinfo  {journal} {Rev. Mod. Phys.}\ }\textbf {\bibinfo {volume}
  {21}},\ \bibinfo {pages} {434} (\bibinfo {year} {1949})}\BibitemShut
  {NoStop}%
\bibitem [{\citenamefont {Parisi}\ and\ \citenamefont
  {Sourlas}(1979)}]{Parisi:1979ka}%
  \BibitemOpen
  \bibfield  {author} {\bibinfo {author} {\bibfnamefont {G.}~\bibnamefont
  {Parisi}}\ and\ \bibinfo {author} {\bibfnamefont {N.}~\bibnamefont
  {Sourlas}},\ }\bibfield  {title} {\bibinfo {title} {{Random Magnetic Fields,
  Supersymmetry and Negative Dimensions}},\ }\href
  {https://doi.org/10.1103/PhysRevLett.43.744} {\bibfield  {journal} {\bibinfo
  {journal} {Phys. Rev. Lett.}\ }\textbf {\bibinfo {volume} {43}},\ \bibinfo
  {pages} {744} (\bibinfo {year} {1979})}\BibitemShut {NoStop}%
\bibitem [{\citenamefont {Gozzi}\ \emph {et~al.}(1989)\citenamefont {Gozzi},
  \citenamefont {Reuter},\ and\ \citenamefont {Thacker}}]{Gozzi:1989bf}%
  \BibitemOpen
  \bibfield  {author} {\bibinfo {author} {\bibfnamefont {E.}~\bibnamefont
  {Gozzi}}, \bibinfo {author} {\bibfnamefont {M.}~\bibnamefont {Reuter}},\ and\
  \bibinfo {author} {\bibfnamefont {W.~D.}\ \bibnamefont {Thacker}},\
  }\bibfield  {title} {\bibinfo {title} {{Hidden BRS invariance in classical
  mechanics. II}},\ }\href {https://doi.org/10.1103/PhysRevD.40.3363}
  {\bibfield  {journal} {\bibinfo  {journal} {Phys. Rev. D}\ }\textbf {\bibinfo
  {volume} {40}},\ \bibinfo {pages} {3363} (\bibinfo {year}
  {1989})}\BibitemShut {NoStop}%
\bibitem [{\citenamefont {Weinberg}(1960)}]{Weinberg:1959nj}%
  \BibitemOpen
  \bibfield  {author} {\bibinfo {author} {\bibfnamefont {S.}~\bibnamefont
  {Weinberg}},\ }\bibfield  {title} {\bibinfo {title} {{High-energy behavior in
  quantum field theory}},\ }\href@noop {} {\bibfield  {journal} {\bibinfo
  {journal} {Phys. Rev.}\ }\textbf {\bibinfo {volume} {118}},\ \bibinfo {pages}
  {838} (\bibinfo {year} {1960})}\BibitemShut {NoStop}%
\bibitem [{\citenamefont {Hahn}\ and\ \citenamefont
  {Zimmermann}(1968)}]{Hahn:1968}%
  \BibitemOpen
  \bibfield  {author} {\bibinfo {author} {\bibfnamefont {Y.}~\bibnamefont
  {Hahn}}\ and\ \bibinfo {author} {\bibfnamefont {W.}~\bibnamefont
  {Zimmermann}},\ }\bibfield  {title} {\bibinfo {title} {{An elementary proof
  of Dyson's power counting theorem}},\ }\href@noop {} {\bibfield  {journal}
  {\bibinfo  {journal} {Commun. Math. Phys.}\ }\textbf {\bibinfo {volume}
  {10}},\ \bibinfo {pages} {330} (\bibinfo {year} {1968})}\BibitemShut
  {NoStop}%
\bibitem [{\citenamefont {Celmaster}\ and\ \citenamefont
  {Gonsalves}(1979)}]{Celmaster:1979km}%
  \BibitemOpen
  \bibfield  {author} {\bibinfo {author} {\bibfnamefont {W.}~\bibnamefont
  {Celmaster}}\ and\ \bibinfo {author} {\bibfnamefont {R.~J.}\ \bibnamefont
  {Gonsalves}},\ }\bibfield  {title} {\bibinfo {title}
  {{Renormalization-prescription dependence of the quantum-chromodynamic
  coupling constant}},\ }\href@noop {} {\bibfield  {journal} {\bibinfo
  {journal} {Phys. Rev. D}\ }\textbf {\bibinfo {volume} {20}},\ \bibinfo
  {pages} {1420} (\bibinfo {year} {1979})}\BibitemShut {NoStop}%
\bibitem [{\citenamefont {Green}\ and\ \citenamefont
  {Moffat}(2021)}]{Green:2021fqft}%
  \BibitemOpen
  \bibfield  {author} {\bibinfo {author} {\bibfnamefont {M.~A.}\ \bibnamefont
  {Green}}\ and\ \bibinfo {author} {\bibfnamefont {J.~W.}\ \bibnamefont
  {Moffat}},\ }\bibfield  {title} {\bibinfo {title} {{Finite Quantum Field
  Theory and Renormalization Group}},\ }\href@noop {} {\bibfield  {journal}
  {\bibinfo  {journal} {Eur. Phys. J. Plus}\ }\textbf {\bibinfo {volume}
  {136}},\ \bibinfo {pages} {919} (\bibinfo {year} {2021})},\ \Eprint
  {https://arxiv.org/abs/2012.04487} {arXiv:2012.04487} \BibitemShut {NoStop}%
\bibitem [{\citenamefont {{F. Wagner}}(2026)}]{Wagner:2026fjx}%
  \BibitemOpen
  \bibfield  {author} {\bibinfo {author} {\bibnamefont {{F. Wagner}}},\
  }\href@noop {} {\bibinfo {title} {{Finite is not enough: Triviality bounds in
  nonlocal field theories}}} (\bibinfo {year} {2026}),\ \Eprint
  {https://arxiv.org/abs/2611.07026} {arXiv:2611.07026 [hep-th]} \BibitemShut
  {NoStop}%
\bibitem [{\citenamefont {{J. C. Criado, J. Jaeckel, and M.
  Spannowsky}}(2025)}]{Criado:2024nlc}%
  \BibitemOpen
  \bibfield  {author} {\bibinfo {author} {\bibnamefont {{J. C. Criado, J.
  Jaeckel, and M. Spannowsky}}},\ }\bibfield  {title} {\bibinfo {title} {{Field
  redefinitions in classical field theory with some quantum perspectives}},\
  }\href {https://doi.org/10.1103/PhysRevD.111.076019} {\bibfield  {journal}
  {\bibinfo  {journal} {Phys. Rev. D}\ }\textbf {\bibinfo {volume} {111}},\
  \bibinfo {pages} {076019} (\bibinfo {year} {2025})},\ \Eprint
  {https://arxiv.org/abs/2408.03369} {arXiv:2408.03369 [hep-ph]} \BibitemShut
  {NoStop}%
\bibitem [{\citenamefont {{R. D. Ball and R. S. Thorne}}(1994)}]{Ball:1993zy}%
  \BibitemOpen
  \bibfield  {author} {\bibinfo {author} {\bibnamefont {{R. D. Ball and R. S.
  Thorne}}},\ }\bibfield  {title} {\bibinfo {title} {{Renormalizability of
  effective scalar field theory}},\ }\href
  {https://doi.org/10.1006/aphy.1994.1109} {\bibfield  {journal} {\bibinfo
  {journal} {Annals Phys.}\ }\textbf {\bibinfo {volume} {236}},\ \bibinfo
  {pages} {117} (\bibinfo {year} {1994})},\ \Eprint
  {https://arxiv.org/abs/hep-th/9310042} {arXiv:hep-th/9310042} \BibitemShut
  {NoStop}%
\bibitem [{\citenamefont {Pius}\ and\ \citenamefont
  {Sen}(2016)}]{Pius:2016jsl}%
  \BibitemOpen
  \bibfield  {author} {\bibinfo {author} {\bibfnamefont {R.}~\bibnamefont
  {Pius}}\ and\ \bibinfo {author} {\bibfnamefont {A.}~\bibnamefont {Sen}},\
  }\bibfield  {title} {\bibinfo {title} {{Cutkosky rules for superstring field
  theory}},\ }\href@noop {} {\bibfield  {journal} {\bibinfo  {journal} {JHEP}\
  }\textbf {\bibinfo {volume} {2016}}\bibfield  {number} {\bibinfo  {number} {
  (10)},\ \bibinfo {pages} {024}},\ }\bibinfo {note} {[Erratum: JHEP 2018 (09),
  122]},\ \Eprint {https://arxiv.org/abs/1604.01783} {arXiv:1604.01783
  [hep-th]} \BibitemShut {NoStop}%
\bibitem [{\citenamefont {Briscese}\ and\ \citenamefont
  {Modesto}(2019)}]{Briscese:2018oyx}%
  \BibitemOpen
  \bibfield  {author} {\bibinfo {author} {\bibfnamefont {F.}~\bibnamefont
  {Briscese}}\ and\ \bibinfo {author} {\bibfnamefont {L.}~\bibnamefont
  {Modesto}},\ }\bibfield  {title} {\bibinfo {title} {{Cutkosky rules and
  perturbative unitarity in Euclidean nonlocal quantum field theories}},\
  }\href {https://doi.org/10.1103/PhysRevD.99.104043} {\bibfield  {journal}
  {\bibinfo  {journal} {Phys. Rev. D}\ }\textbf {\bibinfo {volume} {99}},\
  \bibinfo {pages} {104043} (\bibinfo {year} {2019})},\ \Eprint
  {https://arxiv.org/abs/1803.08827} {arXiv:1803.08827 [gr-qc]} \BibitemShut
  {NoStop}%
\bibitem [{\citenamefont {Koshelev}\ and\ \citenamefont
  {Tokareva}(2021)}]{Koshelev:2021orf}%
  \BibitemOpen
  \bibfield  {author} {\bibinfo {author} {\bibfnamefont {A.~S.}\ \bibnamefont
  {Koshelev}}\ and\ \bibinfo {author} {\bibfnamefont {A.}~\bibnamefont
  {Tokareva}},\ }\bibfield  {title} {\bibinfo {title} {{Unitarity of Minkowski
  nonlocal theories made explicit}},\ }\href
  {https://doi.org/10.1103/PhysRevD.104.025016} {\bibfield  {journal} {\bibinfo
   {journal} {Phys. Rev. D}\ }\textbf {\bibinfo {volume} {104}},\ \bibinfo
  {pages} {025016} (\bibinfo {year} {2021})},\ \Eprint
  {https://arxiv.org/abs/2103.01945} {arXiv:2103.01945 [hep-th]} \BibitemShut
  {NoStop}%
\bibitem [{\citenamefont {Tokareva}(2024)}]{Tokareva:2024sct}%
  \BibitemOpen
  \bibfield  {author} {\bibinfo {author} {\bibfnamefont {A.}~\bibnamefont
  {Tokareva}},\ }\href@noop {} {\bibinfo {title} {{Background-induced complex
  mass states of graviton: quantization and tensor power spectrum}}} (\bibinfo
  {year} {2024}),\ \Eprint {https://arxiv.org/abs/2405.09527} {arXiv:2405.09527
  [gr-qc]} \BibitemShut {NoStop}%
\bibitem [{\citenamefont {Koshelev}\ and\ \citenamefont
  {Naskar}(2025)}]{Koshelev:2025hdj}%
  \BibitemOpen
  \bibfield  {author} {\bibinfo {author} {\bibfnamefont {A.~S.}\ \bibnamefont
  {Koshelev}}\ and\ \bibinfo {author} {\bibfnamefont {A.}~\bibnamefont
  {Naskar}},\ }\bibfield  {title} {\bibinfo {title} {{Cosmic inflation in
  analytic infinite derivative scalar-tensor theories}},\ }\href
  {https://doi.org/10.1088/1475-7516/2025/07/081} {\bibfield  {journal}
  {\bibinfo  {journal} {JCAP}\ }\textbf {\bibinfo {volume} {2025}}\bibfield
  {number} {\bibinfo  {number} { (07)},\ \bibinfo {pages} {081}},\ }\Eprint
  {https://arxiv.org/abs/2504.06035} {arXiv:2504.06035 [gr-qc]} \BibitemShut
  {NoStop}%
\bibitem [{\citenamefont {Shapiro}(2015)}]{Shapiro:2015uxa}%
  \BibitemOpen
  \bibfield  {author} {\bibinfo {author} {\bibfnamefont {I.~L.}\ \bibnamefont
  {Shapiro}},\ }\bibfield  {title} {\bibinfo {title} {{Counting ghosts in the
  ``ghost-free'' non-local gravity}},\ }\href@noop {} {\bibfield  {journal}
  {\bibinfo  {journal} {Phys. Lett. B}\ }\textbf {\bibinfo {volume} {744}},\
  \bibinfo {pages} {67} (\bibinfo {year} {2015})},\ \Eprint
  {https://arxiv.org/abs/1502.00106} {arXiv:1502.00106 [hep-th]} \BibitemShut
  {NoStop}%
\bibitem [{\citenamefont {Jain}\ and\ \citenamefont
  {Joglekar}(2004)}]{Jain:2003ed}%
  \BibitemOpen
  \bibfield  {author} {\bibinfo {author} {\bibfnamefont {A.}~\bibnamefont
  {Jain}}\ and\ \bibinfo {author} {\bibfnamefont {S.~D.}\ \bibnamefont
  {Joglekar}},\ }\bibfield  {title} {\bibinfo {title} {{Causality violation in
  non-local quantum field theory}},\ }\href@noop {} {\bibfield  {journal}
  {\bibinfo  {journal} {Int. J. Mod. Phys. A}\ }\textbf {\bibinfo {volume}
  {19}},\ \bibinfo {pages} {3409} (\bibinfo {year} {2004})},\ \Eprint
  {https://arxiv.org/abs/hep-th/0307208} {arXiv:hep-th/0307208} \BibitemShut
  {NoStop}%
\bibitem [{\citenamefont {Buoninfante}\ \emph {et~al.}(2025)\citenamefont
  {Buoninfante}, \citenamefont {Shao},\ and\ \citenamefont
  {Tokareva}}]{Buoninfante:2024ibt}%
  \BibitemOpen
  \bibfield  {author} {\bibinfo {author} {\bibfnamefont {L.}~\bibnamefont
  {Buoninfante}}, \bibinfo {author} {\bibfnamefont {L.-Q.}\ \bibnamefont
  {Shao}},\ and\ \bibinfo {author} {\bibfnamefont {A.}~\bibnamefont
  {Tokareva}},\ }\bibfield  {title} {\bibinfo {title} {{Nonlocal positivity
  bounds: Islands in terra incognita}},\ }\href
  {https://doi.org/10.1103/37kc-25s3} {\bibfield  {journal} {\bibinfo
  {journal} {Phys. Rev. D}\ }\textbf {\bibinfo {volume} {112}},\ \bibinfo
  {pages} {L021904} (\bibinfo {year} {2025})},\ \Eprint
  {https://arxiv.org/abs/2412.08634} {arXiv:2412.08634 [hep-th]} \BibitemShut
  {NoStop}%
\bibitem [{\citenamefont {Farina}\ \emph {et~al.}(2013)\citenamefont {Farina},
  \citenamefont {Pappadopulo},\ and\ \citenamefont {Strumia}}]{Farina:2013mla}%
  \BibitemOpen
  \bibfield  {author} {\bibinfo {author} {\bibfnamefont {M.}~\bibnamefont
  {Farina}}, \bibinfo {author} {\bibfnamefont {D.}~\bibnamefont
  {Pappadopulo}},\ and\ \bibinfo {author} {\bibfnamefont {A.}~\bibnamefont
  {Strumia}},\ }\bibfield  {title} {\bibinfo {title} {{A modified naturalness
  principle and its experimental tests}},\ }\href
  {https://doi.org/10.1007/JHEP08(2013)022} {\bibfield  {journal} {\bibinfo
  {journal} {JHEP}\ }\textbf {\bibinfo {volume} {2013}}\bibfield  {number}
  {\bibinfo  {number} { (08)},\ \bibinfo {pages} {022}},\ }\Eprint
  {https://arxiv.org/abs/1303.7244} {arXiv:1303.7244 [hep-ph]} \BibitemShut
  {NoStop}%
\bibitem [{\citenamefont {{M. Soldate}}(1987)}]{Soldate:1986mk}%
  \BibitemOpen
  \bibfield  {author} {\bibinfo {author} {\bibnamefont {{M. Soldate}}},\
  }\bibfield  {title} {\bibinfo {title} {{Partial Wave Unitarity and Closed
  String Amplitudes}},\ }\href {https://doi.org/10.1016/0370-2693(87)90302-9}
  {\bibfield  {journal} {\bibinfo  {journal} {Phys. Lett. B}\ }\textbf
  {\bibinfo {volume} {186}},\ \bibinfo {pages} {321} (\bibinfo {year}
  {1987})}\BibitemShut {NoStop}%
\bibitem [{\citenamefont {Chivukula}\ \emph {et~al.}(2003)\citenamefont
  {Chivukula}, \citenamefont {Dicus}, \citenamefont {He},\ and\ \citenamefont
  {Nandi}}]{Chivukula:2003kq}%
  \BibitemOpen
  \bibfield  {author} {\bibinfo {author} {\bibfnamefont {R.~S.}\ \bibnamefont
  {Chivukula}}, \bibinfo {author} {\bibfnamefont {D.~A.}\ \bibnamefont
  {Dicus}}, \bibinfo {author} {\bibfnamefont {H.-J.}\ \bibnamefont {He}},\ and\
  \bibinfo {author} {\bibfnamefont {S.}~\bibnamefont {Nandi}},\ }\bibfield
  {title} {\bibinfo {title} {{Unitarity of the higher dimensional standard
  model}},\ }\href {https://doi.org/10.1016/S0370-2693(03)00553-7} {\bibfield
  {journal} {\bibinfo  {journal} {Phys. Lett. B}\ }\textbf {\bibinfo {volume}
  {562}},\ \bibinfo {pages} {109} (\bibinfo {year} {2003})},\ \Eprint
  {https://arxiv.org/abs/hep-ph/0302263} {arXiv:hep-ph/0302263} \BibitemShut
  {NoStop}%
\bibitem [{\citenamefont {Shaposhnikov}\ and\ \citenamefont
  {Zell}(2024)}]{Shaposhnikov:2023hdc}%
  \BibitemOpen
  \bibfield  {author} {\bibinfo {author} {\bibfnamefont {M.}~\bibnamefont
  {Shaposhnikov}}\ and\ \bibinfo {author} {\bibfnamefont {S.}~\bibnamefont
  {Zell}},\ }\bibfield  {title} {\bibinfo {title} {{Non-Polynomial Interactions
  as a Path Towards a Non-Renormalizable UV-Completion}},\ }\href
  {https://doi.org/10.1016/j.physletb.2024.138804} {\bibfield  {journal}
  {\bibinfo  {journal} {Phys. Lett. B}\ }\textbf {\bibinfo {volume} {855}},\
  \bibinfo {pages} {138804} (\bibinfo {year} {2024})},\ \Eprint
  {https://arxiv.org/abs/2312.13359} {arXiv:2312.13359 [hep-th]} \BibitemShut
  {NoStop}%
\bibitem [{\citenamefont {Draper}\ \emph {et~al.}(2020)\citenamefont {Draper},
  \citenamefont {Knorr}, \citenamefont {Ripken},\ and\ \citenamefont
  {Saueressig}}]{Draper:2020bop}%
  \BibitemOpen
  \bibfield  {author} {\bibinfo {author} {\bibfnamefont {T.}~\bibnamefont
  {Draper}}, \bibinfo {author} {\bibfnamefont {B.}~\bibnamefont {Knorr}},
  \bibinfo {author} {\bibfnamefont {C.}~\bibnamefont {Ripken}},\ and\ \bibinfo
  {author} {\bibfnamefont {F.}~\bibnamefont {Saueressig}},\ }\bibfield  {title}
  {\bibinfo {title} {{Finite Quantum Gravity Amplitudes: No Strings
  Attached}},\ }\href@noop {} {\bibfield  {journal} {\bibinfo  {journal} {Phys.
  Rev. Lett.}\ }\textbf {\bibinfo {volume} {125}},\ \bibinfo {pages} {181301}
  (\bibinfo {year} {2020})},\ \Eprint {https://arxiv.org/abs/2007.00733}
  {arXiv:2007.00733 [hep-th]} \BibitemShut {NoStop}%
\bibitem [{\citenamefont {Brandt}\ \emph {et~al.}(2020)\citenamefont {Brandt},
  \citenamefont {Frenkel},\ and\ \citenamefont {McKeon}}]{Brandt:2018lbe}%
  \BibitemOpen
  \bibfield  {author} {\bibinfo {author} {\bibfnamefont {F.~T.}\ \bibnamefont
  {Brandt}}, \bibinfo {author} {\bibfnamefont {J.}~\bibnamefont {Frenkel}},\
  and\ \bibinfo {author} {\bibfnamefont {D.~G.~C.}\ \bibnamefont {McKeon}},\
  }\bibfield  {title} {\bibinfo {title} {{On restricting to one loop order the
  radiative effects in quantum gravity}},\ }\href
  {https://doi.org/10.1139/cjp-2019-0037} {\bibfield  {journal} {\bibinfo
  {journal} {Can. J. Phys.}\ }\textbf {\bibinfo {volume} {98}},\ \bibinfo
  {pages} {344} (\bibinfo {year} {2020})},\ \Eprint
  {https://arxiv.org/abs/1810.10673} {arXiv:1810.10673 [hep-th]} \BibitemShut
  {NoStop}%
\bibitem [{\citenamefont {{McKeon}}\ \emph {et~al.}(2019)\citenamefont
  {{McKeon}}, \citenamefont {Brandt}, \citenamefont {Frenkel},\ and\
  \citenamefont {Sakoda}}]{Brandt:2019ymg}%
  \BibitemOpen
  \bibfield  {author} {\bibinfo {author} {\bibfnamefont {D.~G.~C.}\
  \bibnamefont {{McKeon}}}, \bibinfo {author} {\bibfnamefont {F.~T.}\
  \bibnamefont {Brandt}}, \bibinfo {author} {\bibfnamefont {J.}~\bibnamefont
  {Frenkel}},\ and\ \bibinfo {author} {\bibfnamefont {G.~S.~S.}\ \bibnamefont
  {Sakoda}},\ }\bibfield  {title} {\bibinfo {title} {{Use of Lagrange
  multiplier fields to eliminate multiloop corrections}},\ }\href
  {https://doi.org/10.1103/PhysRevD.100.125014} {\bibfield  {journal} {\bibinfo
   {journal} {Phys. Rev. D}\ }\textbf {\bibinfo {volume} {100}},\ \bibinfo
  {pages} {125014} (\bibinfo {year} {2019})},\ \Eprint
  {https://arxiv.org/abs/1901.10273} {arXiv:1901.10273} \BibitemShut {NoStop}%
\bibitem [{\citenamefont {McKeon}\ \emph {et~al.}(2025)\citenamefont {McKeon},
  \citenamefont {Brandt}, \citenamefont {Frenkel},\ and\ \citenamefont
  {Martins-Filho}}]{McKeon:2025rmq}%
  \BibitemOpen
  \bibfield  {author} {\bibinfo {author} {\bibfnamefont {D.~G.~C.}\
  \bibnamefont {McKeon}}, \bibinfo {author} {\bibfnamefont {F.~T.}\
  \bibnamefont {Brandt}}, \bibinfo {author} {\bibfnamefont {J.}~\bibnamefont
  {Frenkel}},\ and\ \bibinfo {author} {\bibfnamefont {S.}~\bibnamefont
  {Martins-Filho}},\ }\bibfield  {title} {\bibinfo {title} {{A Renormalizable
  Model of Quantized Gravitational and Matter Fields}},\ }\href
  {https://doi.org/10.1016/j.aop.2025.170101} {\bibfield  {journal} {\bibinfo
  {journal} {Annals Phys.}\ }\textbf {\bibinfo {volume} {480}},\ \bibinfo
  {pages} {170101} (\bibinfo {year} {2025})},\ \Eprint
  {https://arxiv.org/abs/2505.14554} {arXiv:2505.14554 [hep-th]} \BibitemShut
  {NoStop}%
\bibitem [{\citenamefont {Brandt}\ \emph {et~al.}(2026)\citenamefont {Brandt},
  \citenamefont {Frenkel}, \citenamefont {Martins-Filho},\ and\ \citenamefont
  {McKeon}}]{Brandt:2026rqg}%
  \BibitemOpen
  \bibfield  {author} {\bibinfo {author} {\bibfnamefont {F.~T.}\ \bibnamefont
  {Brandt}}, \bibinfo {author} {\bibfnamefont {J.}~\bibnamefont {Frenkel}},
  \bibinfo {author} {\bibfnamefont {S.}~\bibnamefont {Martins-Filho}},\ and\
  \bibinfo {author} {\bibfnamefont {D.~G.~C.}\ \bibnamefont {McKeon}},\
  }\href@noop {} {\bibinfo {title} {{Renormalization of Quantum Gravity with
  Lagrange Multiplier Fields}}} (\bibinfo {year} {2026}),\ \Eprint
  {https://arxiv.org/abs/2610.21706} {arXiv:2610.21706 [hep-th]} \BibitemShut
  {NoStop}%
\bibitem [{\citenamefont {McKeon}\ \emph {et~al.}(2024)\citenamefont {McKeon},
  \citenamefont {Brandt},\ and\ \citenamefont
  {Martins-Filho}}]{McKeon:2024psy}%
  \BibitemOpen
  \bibfield  {author} {\bibinfo {author} {\bibfnamefont {D.~G.~C.}\
  \bibnamefont {McKeon}}, \bibinfo {author} {\bibfnamefont {F.~T.}\
  \bibnamefont {Brandt}},\ and\ \bibinfo {author} {\bibfnamefont
  {S.}~\bibnamefont {Martins-Filho}},\ }\bibfield  {title} {\bibinfo {title}
  {{Field redefinition invariant Lagrange multiplier formalism with gauge
  symmetries}},\ }\href {https://doi.org/10.1140/epjc/s10052-024-12764-z}
  {\bibfield  {journal} {\bibinfo  {journal} {Eur. Phys. J. C}\ }\textbf
  {\bibinfo {volume} {84}},\ \bibinfo {pages} {399} (\bibinfo {year} {2024})},\
  \Eprint {https://arxiv.org/abs/2401.11133} {arXiv:2401.11133} \BibitemShut
  {NoStop}%
\bibitem [{\citenamefont {{A. Bonanno, K. Falls, and R.
  Ferrero}}(2025)}]{Bonanno:2025xdg}%
  \BibitemOpen
  \bibfield  {author} {\bibinfo {author} {\bibnamefont {{A. Bonanno, K. Falls,
  and R. Ferrero}}},\ }\bibfield  {title} {\bibinfo {title} {{Path integral
  measures and diffeomorphism invariance}},\ }\href
  {https://doi.org/10.1007/JHEP05(2025)164} {\bibfield  {journal} {\bibinfo
  {journal} {JHEP}\ }\textbf {\bibinfo {volume} {2025}}\bibfield  {number}
  {\bibinfo  {number} { (05)},\ \bibinfo {pages} {164}},\ }\Eprint
  {https://arxiv.org/abs/2503.02941} {arXiv:2503.02941 [hep-th]} \BibitemShut
  {NoStop}%
\bibitem [{\citenamefont {Lowenstein}\ and\ \citenamefont
  {Zimmermann}(1975)}]{Lowenstein:1975ps}%
  \BibitemOpen
  \bibfield  {author} {\bibinfo {author} {\bibfnamefont {J.~H.}\ \bibnamefont
  {Lowenstein}}\ and\ \bibinfo {author} {\bibfnamefont {W.}~\bibnamefont
  {Zimmermann}},\ }\bibfield  {title} {\bibinfo {title} {{The power counting
  theorem for Feynman integrals with massless propagators}},\ }\href
  {https://doi.org/10.1007/BF01609059} {\bibfield  {journal} {\bibinfo
  {journal} {Commun. Math. Phys.}\ }\textbf {\bibinfo {volume} {44}},\ \bibinfo
  {pages} {73} (\bibinfo {year} {1975})}\BibitemShut {NoStop}%
\bibitem [{\citenamefont {Machacek}\ and\ \citenamefont
  {Vaughn}(1985)}]{Machacek:1984zw}%
  \BibitemOpen
  \bibfield  {author} {\bibinfo {author} {\bibfnamefont {M.~E.}\ \bibnamefont
  {Machacek}}\ and\ \bibinfo {author} {\bibfnamefont {M.~T.}\ \bibnamefont
  {Vaughn}},\ }\bibfield  {title} {\bibinfo {title} {{Two Loop Renormalization
  Group Equations in a General Quantum Field Theory. 3. Scalar Quartic
  Couplings}},\ }\href {https://doi.org/10.1016/0550-3213(85)90040-9}
  {\bibfield  {journal} {\bibinfo  {journal} {Nucl. Phys. B}\ }\textbf
  {\bibinfo {volume} {249}},\ \bibinfo {pages} {70} (\bibinfo {year}
  {1985})}\BibitemShut {NoStop}%
\bibitem [{\citenamefont {Luo}\ \emph {et~al.}(2003)\citenamefont {Luo},
  \citenamefont {Wang},\ and\ \citenamefont {Xiao}}]{Luo:2002ti}%
  \BibitemOpen
  \bibfield  {author} {\bibinfo {author} {\bibfnamefont {M.-x.}\ \bibnamefont
  {Luo}}, \bibinfo {author} {\bibfnamefont {H.-w.}\ \bibnamefont {Wang}},\ and\
  \bibinfo {author} {\bibfnamefont {Y.}~\bibnamefont {Xiao}},\ }\bibfield
  {title} {\bibinfo {title} {{Two loop renormalization group equations in
  general gauge field theories}},\ }\href
  {https://doi.org/10.1103/PhysRevD.67.065019} {\bibfield  {journal} {\bibinfo
  {journal} {Phys. Rev. D}\ }\textbf {\bibinfo {volume} {67}},\ \bibinfo
  {pages} {065019} (\bibinfo {year} {2003})},\ \Eprint
  {https://arxiv.org/abs/hep-ph/0211440} {arXiv:hep-ph/0211440} \BibitemShut
  {NoStop}%
\bibitem [{\citenamefont {{G. Kleppe and R. P.
  Woodard}}(1993)}]{Kleppe:1993two}%
  \BibitemOpen
  \bibfield  {author} {\bibinfo {author} {\bibnamefont {{G. Kleppe and R. P.
  Woodard}}},\ }\bibfield  {title} {\bibinfo {title} {{Two loop calculations
  using nonlocal regularization}},\ }\href
  {https://doi.org/10.1006/aphy.1993.1006} {\bibfield  {journal} {\bibinfo
  {journal} {Annals Phys.}\ }\textbf {\bibinfo {volume} {221}},\ \bibinfo
  {pages} {106} (\bibinfo {year} {1993})}\BibitemShut {NoStop}%
\end{thebibliography}%

\end{document}